\documentclass[superscriptaddress,nobibnotes,amsmath,amssymb,notitlepage,twocolumn,prb,longbibliography]{revtex4-1}

\usepackage{mathptmx}
\usepackage{graphicx,color,hyperref}
\hypersetup{colorlinks=true, linkcolor=blue, citecolor=blue, urlcolor=blue}

\begin{document}

\title{Quantum Geometric Bounds in Topological Matter from Calibrated Geometry}

\author{Giandomenico Palumbo}
\email{giandomenico.palumbo@gmail.com}
\affiliation{CFisUC, Department of Physics, University of Coimbra, Rua Larga, 3004-516 Coimbra, Portugal}

\date{\today}

\begin{abstract}
		Quantum geometric bounds constrain the quantum metric of Bloch bands through their topology and are well established for Chern and Euler bands in two dimensions, but they remain much less understood in three and higher dimensions. In this work, we show that calibrated geometry provides a natural framework for these bounds. Treating the occupied projector as a map into its symmetry-constrained target space, we bound the quantum volume through the comass of closed characteristic forms. In three-dimensional chiral systems, we find that the Dixmier--Douady invariant bounds the quantum volume and that, in the minimal three-band model, the occupied projectors form a Berger sphere whose volume form is proportional to the tensor Berry curvature of the associated bundle gerbe. In four dimensions, we derive a joint bound on the quantum volume of oriented real rank-four Bloch bundles in terms of their second Euler and first Pontryagin numbers. This bound is optimal among all combinations of the Euler and Pontryagin forms and is attained by explicit periodic Bloch projectors. Our results establish calibrated geometry as a general tool for identifying quantum geometric bounds in topological matter.
\end{abstract}

\maketitle

\section{Introduction}
\label{sec:introduction}

The quantum metric, which measures the distance between neighboring Bloch eigenspaces \cite{ProvostVallee1980,Resta2011,MeraMitscherling2022,BouhonTimmelSlager2023,OanceaMielingPalumbo2026}, plays a central role in the physics of Bloch bands \cite{YuEtAl2025Review}. It determines the gauge-invariant contribution to the Wannier spread \cite{MarzariVanderbilt1997}, while its physical consequences include contributions to flat-band superfluidity \cite{PeottaTorma2015,XieEtAl2020}, the dynamics of wave packets \cite{Lapa2019,NorthePalumboEtAl2022,LiuPalumboDiLiberto2025}, signatures of nodal bands \cite{SalernoGoldmanPalumbo2020,LinPalumbo2024} and an inequality relating the Drude weight to orbital magnetization \cite{ShinadaNagaosa2025}. Optical sum rules also relate the gauge-invariant Wannier spread \cite{SouzaWilkensMartin2000,JankowskiSlagerLange2025} and the variance of velocity \cite{AbreuEtAl2026} to absorption spectra. Moreover, the quantum metric and the related quantum Fisher information have been measured in superconducting, photonic and solid-state spin systems \cite{TanEtAl2019,GianfrateEtAl2020,YuEtAl2022QFI,ChenEtAl2022}.\\
For a Chern band in two dimensions, the pointwise determinant inequality \cite{Roy2014} yields a lower bound on the quantum volume, whose saturation has a K\"ahler interpretation \cite{MeraOzawa2021,OzawaMera2021}, while for a massive Dirac Hamiltonian the Chern number follows from the cigar geometry of the momentum-space quantum metric \cite{Palumbo2018Cigar}. Euler bands obey a related bound \cite{KwonYang2024,JankowskiEtAl2025}. In time-reversal-invariant insulators, Wilson-loop windings bound the integrated quantum metric through the Kane--Mele $\mathbb{Z}_2$ index \cite{YuHerzogArbeitmanBernevig2025}, spin topology constrains it even when this index is trivial \cite{JankowskiSlagerLange2025}, and the Fu--Kane--Mele invariant bounds the quantum volume of three-dimensional Dirac models \cite{LimJungQianYang2026}. Optical sum rules connect integrated metric components to topological gaps \cite{OnishiFu2024}. Quantum geometric bounds have also been verified in quantum metrology with a synthetic Chern insulator \cite{YuEtAl2024Metrology} and tested in ionic and covalent insulators with inelastic x-ray scattering \cite{BalutBradlynCollinsAbbamonte2026}, and they constrain the observation of Casimir repulsion in real materials \cite{Grushin2026Casimir}. In higher dimensions, winding and Chern numbers bound the quantum volume of Dirac Hamiltonians \cite{MeraZhangGoldman2022}, while recent works have derived determinant bounds for complex doublets \cite{ZhaoPanYangWu2026} and Kramers pairs \cite{LimJungQianYang2026}, and analyzed quaternionic saturation on the four-sphere and four-torus \cite{HwangYuCho2026}. However, quantum geometric bounds of general multiband systems are much less understood beyond two dimensions, and two questions arise. How does the Dixmier--Douady invariant \cite{PalumboGoldman2018,PalumboGoldman2019,Palumbo2021NonAbelianTensor,ZhuZhengZhuPalumbo2021,ChenEtAl2022,JankowskiSlagerPalumbo2026,JankowskiPalumboSlager2026} constrain the quantum volume of Bloch bands in three-dimensional chiral topological insulators? When a real occupied bundle carries two characteristic numbers, such as the second Euler and first Pontryagin numbers in four-dimensional topological matter \cite{BouhonZhuSlagerPalumbo2024}, can fixing both force a larger volume than either requires separately?\\
In this work, we address these questions by treating the occupied projector as a map into its symmetry-constrained target space, whose pullback metric is nothing but the quantum metric. A closed differential form on the target then bounds the signed density of a characteristic number through its comass, namely the largest absolute value of the form on an orthonormal tangent frame, which is the central notion of calibrated geometry \cite{HarveyLawson1982}. This gives a pointwise inequality, while equality after integration also requires the density to keep a fixed sign on the regular part of the Brillouin zone. Several known bounds are special cases of this construction. In fact, the Wirtinger inequality, from which the Chern bound follows \cite{MeraOzawa2021}, is the statement that the K\"ahler form of a K\"ahler manifold (here the complex Grassmannian), is a calibration \cite{HarveyLawson1982,Tasaki1985}, and the Euler bound follows in the same way from the K\"ahler form of the oriented real Grassmannian of two-planes. Similarly, the four-dimensional determinant bounds for Kramers pairs \cite{LimJungQianYang2026,HwangYuCho2026} are the quaternionic counterpart, built on the Kraines four-form \cite{Kraines1966}. By contrast, a $\mathbb{Z}_2$ index is a torsion invariant with no closed-form representative, so a calibration constrains it only through an integer-valued lift, such as the spin Chern number in the presence of a spin gap \cite{JankowskiSlagerLange2025}, while the Wilson-loop bound \cite{YuHerzogArbeitmanBernevig2025} rests on a different mechanism.\\
In the minimal three-band chiral model \cite{PalumboGoldman2019}, we will show that the occupied projectors form a Berger sphere \cite{BrownSusskind2019}. Its calibrated geometry explains the proportionality between the tensor Berry curvature three-form associated to the bundle gerbe and the quantum volume form found in Refs.~\cite{PalumboGoldman2018,ZhuZhengZhuPalumbo2021}. Integrating this relation gives a lower bound on the quantum volume in terms of the absolute value of the Dixmier--Douady (DD) invariant. More generally, for sublattices with $r+1$ and $r$ orbitals, the isolated negative-energy sector defines a complex Stiefel frame \cite{DaiZhao2024}. Its projector metric differs from the bi-invariant metric of $SU(r+1)$ in a single tangent direction, which fixes the exact comass of the canonical three-form at every rank. For balanced sublattices, we will show that the Cartan calibration \cite{Tasaki1985,Hitchin2023} extends the bound derived for chiral Dirac Hamiltonians in Ref.~\cite{MeraZhangGoldman2022} to arbitrary $U(n)$ maps with $n\geq2$.\\
Finally, we remind that for four oriented real occupied bands, the second Euler number is already realized in explicit Bloch models \cite{BouhonZhuSlagerPalumbo2024}, while the corresponding calibrations and volume-minimizing cycles in real Grassmannians have been studied in mathematics \cite{GluckMorganZiller1989,GluckMackenzieMorgan1995,Gu1998,DadokHarvey1999}. Here, we will express this geometry in terms of the occupied Euler and Pontryagin numbers and construct periodic Bloch projectors that attain the resulting joint bound on $T^4$ for every pair of charges compatible with a spin lift of the occupied bundle. The inequality itself, however, only requires orientability and a fixed real structure.\\
 Our results show that calibrated geometry provides a natural framework to identify quantum geometric bounds in topological phases of matter.

\section{Calibrated geometry of Bloch projectors}
\label{sec:framework}

We consider a Bloch Hamiltonian on a compact $d$-dimensional Brillouin zone $X^d$, with a fixed-rank spectral projector $P(\mathbf k)=P^2(\mathbf k)=P^\dagger(\mathbf k)$. The selected bands need only be separated from the remaining spectrum, and for a chiral Hamiltonian with unequal sublattices this condition need not imply a gap at zero energy \cite{DaiZhao2024}. The projector defines a map $P:X^d\rightarrow M$ into the manifold $M$ of allowed projectors \cite{MeraOzawa2021,BouhonTimmelSlager2023}. We use $i,j,k,l$ for momentum coordinates and $a,b,c,d$ for local coordinates on the target manifold $M$, with ranges fixed by the respective dimensions, while the Levi--Civita symbols, $\epsilon^{123}=+1$ in three dimensions and $\epsilon^{1234}=+1$ in four dimensions, fix the orientation of the Brillouin zone. The natural metric of $M$ induces the quantum metric \cite{ProvostVallee1980,Resta2011,MeraOzawa2021}
\begin{equation}
g_{ij}=\frac12\operatorname{Tr}(\partial_iP\,\partial_jP),
\label{eq:projector_quantum_metric}
\end{equation}
with quantum volume \cite{OzawaMera2021,MeraOzawa2021}
\begin{equation}
V_g[P]=\int_{X^d}d^dk\,\rho_g(\mathbf k),\qquad
\rho_g=\sqrt{\det g}.
\label{eq:projector_quantum_volume}
\end{equation}
Let $Q$ denote a topological charge represented by a closed, completely antisymmetric rank-$d$ tensor $T^Q_{a_1\cdots a_d}$ on $M$. Here, closed means $\partial_{[a_0}T^Q_{a_1\cdots a_d]}=0$, with brackets denoting antisymmetrization with unit weight. Locally, denote the coordinates of the projector map by $x^a(\mathbf k)$, so that $\partial_i x^a$ are its tangent components. The momentum-space topological density is
\begin{equation}
\rho_Q(\mathbf k)=T^Q_{a_1\cdots a_d}[x(\mathbf k)]
\prod_{s=1}^{d}\partial_s x^{a_s},\qquad
\int_{X^d}d^dk\,\rho_Q=N_Q Q.
\label{eq:topological_form_normalization}
\end{equation}
The positive factor $N_Q$ specifies the normalization of the characteristic charge, and we use the same orientation for the momentum coordinates in the volume and charge integrals. If $u_1,\ldots,u_d$ are orthonormal tangent vectors of $M$, the comass \cite{HarveyLawson1982} is
\begin{equation}
c_Q=\sup_{u_1,\ldots,u_d}
\left|T^Q_{a_1\cdots a_d}u_1^{a_1}\cdots u_d^{a_d}\right|.
\label{eq:characteristic_form_comass}
\end{equation}
The supremum is taken over oriented orthonormal frames, so that $c_Q$ measures the largest value of the characteristic density on any unit tangent $d$-plane, and the pointwise calibration inequality reads
\begin{equation}
|\rho_Q(\mathbf k)|\leq c_Q\rho_g(\mathbf k),
\label{eq:local_comass_inequality}
\end{equation}
and consequently
\begin{equation}
V_g[P]\geq\frac1{c_Q}\int_{X^d}d^dk\,|\rho_Q|
\geq\frac{N_Q}{c_Q}|Q|.
\label{eq:general_quantum_volume_bound}
\end{equation}
The first inequality follows by integrating the pointwise estimate, while the second follows from the triangle inequality. Equality therefore requires both the saturation of the local calibration and a characteristic density of fixed sign.

The coefficient in Eq.~\eqref{eq:general_quantum_volume_bound} depends on the closed tensor chosen to represent the cohomology class, since tensors with the same integrated periods need not have the same comass. In what follows, we use the canonical invariant tensors on the corresponding homogeneous manifolds \cite{Tasaki1985,GluckMorganZiller1989}, and we distinguish the optimal coefficient for this choice from the existence of a globally saturating Bloch map, which also requires the corresponding tangent planes and orientation to be realized throughout the Brillouin zone.

For a fixed representative $T^Q$, local equality in Eq.~\eqref{eq:local_comass_inequality} requires
\begin{equation}
|\rho_Q(\mathbf k)|=c_Q\sqrt{\det g(\mathbf k)}. \label{eq:local_calibration_equality}
\end{equation}
At a regular momentum, the vectors $\partial_i x^a$ span an oriented tangent plane of $M$, and equality means that its orthonormalization maximizes $T^Q_{a_1\cdots a_d}/c_Q$, in the calibration sense of Ref.~\cite{HarveyLawson1982}. We then define the local ratio
\begin{equation}
\eta_Q(\mathbf k)=\frac{|\rho_Q(\mathbf k)|}{c_Q\rho_g(\mathbf k)},\qquad 0\leq\eta_Q\leq 1, \label{eq:local_calibration_ratio}
\end{equation}
defined at the points where the induced metric has full rank, while in volume integrals its value may be set to zero where $\rho_g=0$, since these points contribute no volume. A locally calibrated projector satisfies $\eta_{Q}=1$, whereas in a nonminimal classifying space values of $\eta_{Q}$ close to unity measure how close the tangent plane of the Bloch image is to the contact set.

Global saturation also requires the characteristic density to retain its orientation. In fact, Eq.~\eqref{eq:local_calibration_ratio} gives the exact decomposition
\begin{equation}
\begin{aligned}
V_g-\frac{N_Q}{c_Q}|Q|={}&\int_{X^d}d^dk\,\rho_g(1-\eta_Q)\\
&+\frac1{c_Q}\left[\int_{X^d}d^dk\,|\rho_Q|
-\left|\int_{X^d}d^dk\,\rho_Q\right|\right].
\end{aligned} \label{eq:quantum_volume_excess_decomposition}
\end{equation}
The first term measures the departure of the tangent geometry from the calibrating tangent planes, while the second measures cancellations between regions of the Brillouin zone in which the topological density has opposite sign, and exact saturation requires both contributions to vanish. This distinction already appears in two-band Chern insulators, as we discuss in Sec.~\ref{subsec:chern_euler}.

Importantly, the calibration structure depends only on the spectral projector and not on the band dispersion. A spectral deformation $H(\mathbf{k})\to f[H(\mathbf{k})]$ that leaves the selected eigenspaces unchanged does not modify $P(\mathbf{k})$, and it therefore leaves unchanged the quantum metric, the characteristic density and the calibration ratio. Thus, band flattening alone can neither improve nor destroy quantum-geometric saturation.

For a smooth calibrated immersion with fixed topological number, the volume is stationary under smooth deformations that preserve the relevant symmetry and regularity assumptions \cite{HarveyLawson1982}, although this observation does not give a uniform quadratic estimate near rank-deficient points. In particular, a smooth map $T^{d}\to S^{d}$ with $d\geq2$ cannot have full rank everywhere, since it would otherwise define a covering map, as already noted for two-band Chern insulators \cite{MeraOzawa2021}. However, these critical points do not affect the validity of Eq.~\eqref{eq:general_quantum_volume_bound}.

\subsection{Chern and Euler bounds in two dimensions}
\label{subsec:chern_euler}

We briefly recover two familiar bounds, which fix the normalization of the quantum metric and illustrate the general construction. For a complex rank-$r$ occupied projector, the classifying space is the Grassmannian $\mathrm{Gr}_{r}(\mathbb{C}^{N})$, and we choose the sign of its K\"ahler form $\omega$ so that $P^*\omega=F/2$, where $F$ is the trace of the occupied Berry curvature \cite{MeraOzawa2021}. The Wirtinger inequality \cite{HarveyLawson1982} then gives
\begin{equation}
\sqrt{\det g}\geq\frac12|F_{12}|,\qquad V_g\geq\pi|C_1|,
\label{eq:chern_quantum_volume_bound}
\end{equation}
with $C_1=(2\pi)^{-1}\int_{\mathrm{BZ}}d^2k\,F_{12}$, in agreement with Refs.~\cite{Roy2014,MeraOzawa2021,OzawaMera2021}. In the two-band case, the target $\mathbb{CP}^{1}\simeq S^2$ is two-dimensional and the local inequality is an equality wherever the map has rank two, while global saturation still requires a Berry curvature of fixed sign. A paradigmatic example in which this condition fails is the Qi--Wu--Zhang model in its topological phase \cite{QiWuZhang2006,MeraOzawa2021}.

For an oriented real rank-two occupied subspace, we write $a_E=\langle u_1|du_2\rangle$ in a local oriented orthonormal frame and $F_E=da_E$. The state $|u_E\rangle=(|u_1\rangle-i|u_2\rangle)/\sqrt2$ has Berry connection $i\langle u_E|du_E\rangle=a_E$ and Fubini--Study metric equal to half the real projector metric. The same inequality therefore gives
\begin{equation}
\sqrt{\det g^E}\geq |F_{E,12}|,\qquad V_E\geq2\pi|\chi_1|,
\label{eq:euler_quantum_volume_bound}
\end{equation}
where $\chi_1=(2\pi)^{-1}\int_{\mathrm{BZ}}d^2k\,F_{E,12}$ is the Euler number \cite{KwonYang2024,JankowskiEtAl2025}. Thus, the Chern and Euler problems realize the same calibration mechanism on different classifying spaces. Wilson-loop eigenphases yield a lower bound on the integrated quantum metric for a nontrivial Kane--Mele $\mathbb{Z}_2$ index \cite{YuHerzogArbeitmanBernevig2025}. Even when this index is trivial, a nonzero spin Chern number can constrain the metric if the projected spin operator has a spectral gap \cite{JankowskiSlagerLange2025}.

Saturation of the Wilson-loop bound on the integrated metric trace defines Wilson-loop-ideal bands \cite{AzamEtAl2026}. For a Chern band, saturation of the trace bound requires both equality in the quantum-volume bound of Eq.~\eqref{eq:chern_quantum_volume_bound} and an isotropic metric in the coordinates used to take the trace \cite{Roy2014,NorthePalumboEtAl2022}. Zhao \emph{et al.} showed that an isolated band with nonzero Chern number cannot saturate this trace bound in a two-dimensional tight-binding model with finitely many bands and strictly finite-range hopping \cite{ZhaoGeRyuYu2026}. We now turn to the three- and four-dimensional quantum-volume bounds.

\section{Three-dimensional calibrated chiral geometry}
\label{sec:three_dimensions}

Three-dimensional chiral systems provide the first examples in which the relevant characteristic tensor has three antisymmetric indices rather than two. For equal sublattices, an invertible off-diagonal block yields a fully gapped conventional class-AIII insulator \cite{SchnyderEtAl2008}. For chiral symmetry with non-equal sublattices (CSNES), instead, a zero-energy flat band remains, but the negative-energy projector is isolated under the full-rank condition \cite{DaiZhao2024}. Their geometry depends essentially on whether the two chiral sectors have the same dimension. In particular, conventional class-AIII systems are described by unitary matrices and by the Cartan rank-three tensor, whereas CSNES systems with one additional state in one sublattice are described by complex Stiefel manifolds, and the minimal three-band model belongs to the latter family.

\subsection{Conventional class-AIII systems with equal sublattices}
\label{subsec:balanced}

We consider a gapped class-AIII Hamiltonian with the same number $n$ of states in the two chiral sectors. In the basis in which the chiral operator reads $\Gamma=\mathrm{diag}(\mathbf{1}_{n},-\mathbf{1}_{n})$, the Hamiltonian takes the off-diagonal form
\begin{equation}
H(\mathbf{k}) = \begin{pmatrix} 0 & D(\mathbf{k}) \\
D^{\dagger}(\mathbf{k}) & 0 \end{pmatrix}, \label{eq:aiii_balanced_hamiltonian}
\end{equation}
and a bulk gap at zero energy requires $D(\mathbf{k})$ to be invertible over the whole Brillouin zone. The polar decomposition defines the unitary matrix
\begin{equation}
q = D (D^{\dagger}D)^{-1/2}, \qquad q^{\dagger}q = qq^{\dagger} = \mathbf{1}_{n}, \label{eq:aiii_balanced_unitary}
\end{equation}
and spectral flattening gives $h=\bigl(\begin{smallmatrix}0&q\\q^{\dagger}&0\end{smallmatrix}\bigr)$, with $h^{2}=\mathbf{1}_{2n}$. The negative-energy projector is
\begin{equation}
P_{-} = \frac{1}{2} (\mathbf{1}_{2n}-h). \label{eq:aiii_balanced_projector}
\end{equation}
Introducing the matrix-valued connection
\begin{equation}
\theta_i=q^\dagger\partial_iq,\qquad \theta_i^\dagger=-\theta_i, \label{eq:aiii_maurer_cartan}
\end{equation}
the quantum metric induced by Eq.~\eqref{eq:aiii_balanced_projector} reads
\begin{equation}
g_{ij} = -\frac{1}{4} \mathrm{Tr} (\theta_{i}\theta_{j}). \label{eq:aiii_balanced_metric}
\end{equation}
In other words, the Bloch geometry is induced by the bi-invariant metric of $U(n)$, with the normalization fixed by the occupied projector.

The three-dimensional winding number \cite{SchnyderEtAl2008} is
\begin{equation}
\nu_3=\frac1{24\pi^2}\int_{T^3}d^3k\,\epsilon^{ijk}\operatorname{Tr}(\theta_i\theta_j\theta_k)\in\mathbb Z, \label{eq:aiii_balanced_winding}
\end{equation}
and only the $SU(n)$ part of the unitary map contributes to it, so that a nonzero three-dimensional winding requires $n\geq2$. The corresponding normalized Cartan tensor is
\begin{equation}
C_{ijk}=\frac1{8\pi^2}\operatorname{Tr}\bigl(\theta_i[\theta_j,\theta_k]\bigr). \label{eq:aiii_cartan_form}
\end{equation}
On three Lie-algebra tangent vectors it has the evaluation $C_{abc}X^aY^bZ^c=\operatorname{Tr}(X[Y,Z])/(8\pi^2)$. The Cartan tensor is a classical calibration on compact simple Lie groups, whose maximizing tangent planes include the three-dimensional subgroups generated by highest roots \cite{Tasaki1985,Hitchin2023}. With the metric normalization of Eq.~\eqref{eq:aiii_balanced_metric}, we show in Appendix~\ref{app:cartan_calibration} that its comass is
\begin{equation}
c_{\mathrm AIII}=\frac{\sqrt2}{\pi^2}, \label{eq:aiii_cartan_comass}
\end{equation}
and the calibration inequality gives
\begin{equation}
V_{g}^{\mathrm{even}} \geq \frac{\pi^{2}}{\sqrt{2}} |\nu_{3}|. \label{eq:aiii_balanced_volume_bound}
\end{equation}
For the four-band chiral Dirac family, Eq.~\eqref{eq:aiii_balanced_volume_bound} coincides with the bound derived for chiral Dirac Hamiltonians in Ref.~\cite{MeraZhangGoldman2022}, and the calibration argument shows that the same coefficient holds for any number of bands.

Local saturation requires the tangent three-plane of the unitary map to coincide with a calibrated $SU(2)$ subalgebra, up to the action of the unitary group. For $n=2$, the full target is $U(2)$ and a saturating subfamily is given by
\begin{equation}
q = n_{0}\mathbf{1}_{2} + i \sum_{a=1}^{3} n_{a}\sigma_{a}, \qquad n_0^2+\sum_{a=1}^{3}n_a^2=1, \label{eq:aiii_su2_parameterization}
\end{equation}
which takes values in $SU(2)\simeq S^{3}$. On this subfamily, Eq.~\eqref{eq:aiii_balanced_metric} reduces to the target metric $g^Q_{ab}=\tfrac12(\delta_{ab}-n_an_b)$ restricted to tangent vectors of the unit three-sphere, with $a,b=0,1,2,3$ in these ambient coordinates, and the quantum volume of the target is
\begin{equation}
\mathrm{Vol}_{g}(S^{3}) = \frac{\pi^{2}}{\sqrt{2}}, \label{eq:aiii_su2_quantum_volume}
\end{equation}
so that a smooth degree-one map with nonnegative Jacobian realizes equality in Eq.~\eqref{eq:aiii_balanced_volume_bound}. Such maps from $T^3$ to $S^3$ exist, since one can map an embedded ball onto the sphere and take the map constant outside that ball. For $n>2$, a constant embedding of the same $SU(2)$ block into $U(n)$ remains calibrated, whereas a deformation outside the calibrated contact set produces a nonnegative local excess volume at fixed winding number, as long as the chiral gap remains open.

\subsection{Chiral symmetry with non-equal sublattices (CSNES)}
\label{subsec:stiefel}

We now consider chiral Hamiltonians with one additional state in one sublattice, as in Lieb- and dice-type lattices \cite{DaiZhao2024}. The chiral operator reads $\Gamma=\mathrm{diag}(\mathbf{1}_{r+1},-\mathbf{1}_{r})$, and the Hamiltonian takes the form
\begin{equation}
H(\mathbf{k}) = \begin{pmatrix} 0 & D(\mathbf{k}) \\
D^{\dagger}(\mathbf{k}) & 0 \end{pmatrix}, \label{eq:stiefel_chiral_hamiltonian}
\end{equation}
where $D$ is an $(r+1)\times r$ matrix. We assume that $D$ has maximal column rank at every momentum,
\begin{equation}
\mathrm{rank}\,D(\mathbf{k}) = r, \label{eq:stiefel_full_rank_condition}
\end{equation}
so that the spectrum contains $r$ positive-energy bands, $r$ negative-energy bands and one zero-energy flat band enforced by the sublattice imbalance. Although the spectrum is not fully gapped at zero energy, the negative-energy sector remains separated from the zero-energy band by a finite gap under the rank condition in Eq.~\eqref{eq:stiefel_full_rank_condition}. The polar decomposition gives
\begin{equation}
q = D (D^{\dagger}D)^{-1/2}, \qquad q^{\dagger}q = \mathbf{1}_{r}, \label{eq:stiefel_frame}
\end{equation}
whose columns form an orthonormal $r$-frame in $\mathbb{C}^{r+1}$. The classifying space is therefore the complex Stiefel manifold
\begin{equation}
V_{r}(\mathbb{C}^{r+1}) = \frac{U(r+1)}{U(1)}, \label{eq:stiefel_target}
\end{equation}
as in the classification of Ref.~\cite{DaiZhao2024}. Importantly, the one-orbital imbalance is essential here. For imbalance $s\geq2$, the inclusion $U(s)\hookrightarrow U(r+s)$ is an isomorphism on $\pi_3$, and the long exact sequence of the Stiefel fibration then gives $\pi_3[U(r+s)/U(s)]=0$, so that no three-dimensional winding survives.

When the sublattice dimensions differ by one, this manifold admits a useful global description. Denoting by $n$ the normalized vector orthogonal to all columns of $q$, its phase can be fixed uniquely by requiring the matrix $U=(n,q)$ to satisfy $\det U=1$, which gives the diffeomorphism
\begin{equation}
V_{r}(\mathbb{C}^{r+1}) \simeq SU(r+1). \label{eq:stiefel_su_diffeomorphism}
\end{equation}
The topological integer can then be written as
\begin{equation}
\nu_3=\frac1{24\pi^2}\int_{T^3}d^3k\,\epsilon^{ijk}\operatorname{Tr}(\theta_i\theta_j\theta_k),\qquad \theta_i=U^\dagger\partial_iU. \label{eq:stiefel_winding_number}
\end{equation}
The spectrally flattened Hamiltonian has eigenvalues $-1$, $0$ and $+1$, and the projector onto the negative-energy bands is
\begin{equation}
P_{-} = \frac{1}{2} \begin{pmatrix} qq^{\dagger} & -q \\
-q^{\dagger} & \mathbf{1}_{r} \end{pmatrix}. \label{eq:stiefel_negative_projector}
\end{equation}
However, its quantum metric is not the bi-invariant metric inherited from Eq.~\eqref{eq:stiefel_su_diffeomorphism}. Decomposing a tangent variation of the frame as
\begin{equation}
\partial_iq=qB_i+n w_i,\qquad B_i=q^\dagger\partial_iq,\quad w_i=n^\dagger\partial_iq, \label{eq:stiefel_tangent_decomposition}
\end{equation}
where $B_i$ is anti-Hermitian, the metric induced by Eq.~\eqref{eq:stiefel_negative_projector} reads
\begin{equation}
g_{ij}=\frac14\operatorname{Re}\operatorname{Tr}(B_i^\dagger B_j)+\frac12\operatorname{Re}(w_iw_j^\dagger), \label{eq:stiefel_quantum_metric}
\end{equation}
where the two contributions describe the motion inside the $r$-frame and the motion of the frame into its orthogonal complement, namely the flat-band direction, respectively. The matrix connection of the completed frame $U$ is
\begin{equation}
\theta_i=U^\dagger\partial_iU=\begin{pmatrix}-\operatorname{Tr}B_i&w_i\\-w_i^\dagger&B_i\end{pmatrix}, \label{eq:stiefel_maurer_cartan}
\end{equation}
and the canonical antisymmetric rank-three tensor
\begin{equation}
S^{(r)}_{ijk}=\frac1{8\pi^2}\operatorname{Tr}\bigl(\theta_i[\theta_j,\theta_k]\bigr), \label{eq:stiefel_three_form}
\end{equation}
satisfies $\nu_3=(1/6)\int_{T^3}d^3k\,\epsilon^{ijk}S^{(r)}_{ijk}$. Denoting by
\begin{equation}
c_r=\sup_{u_1,u_2,u_3}\bigl|S^{(r)}_{abc}u_1^au_2^bu_3^c\bigr|, \label{eq:stiefel_comass_definition}
\end{equation}
its comass for the projector metric, we find
\begin{equation}
 c_r=\frac{\sqrt{r+3}}{\pi^2},\qquad
 V_g^{\mathrm{odd}}\geq\frac{\pi^2}{\sqrt{r+3}}\,|\nu_3|.
 \label{eq:stiefel_general_volume_bound}
\end{equation}
The rank dependence comes from the diagonal generator that rotates the columns of $q$ by a common phase and rotates $n$ by the compensating phase. Relative to the bi-invariant metric on $SU(r+1)$, the squared length along this direction is rescaled by the factor $1/(r+1)$, while all orthogonal directions keep their lengths. In Appendix~\ref{app:higher_rank_stiefel}, we use this fact to bound every tangent three-plane and exhibit a frame attaining the bound, which proves pointwise sharpness for the canonical form in Eq.~\eqref{eq:stiefel_three_form}. Global saturation also requires an integrable family of calibrated tangent planes with consistent orientation, which we exhibit on $T^3$ for $r=1$.

\subsection{Minimal three-band model}
\label{subsec:three_band}

The case $r=1$ is special, because
\begin{equation}
V_{1}(\mathbb{C}^{2}) \simeq SU(2) \simeq S^{3}. \label{eq:three_band_stiefel_target}
\end{equation}
Writing
\begin{equation}
q = \begin{pmatrix} z_{1} \\
z_{2} \end{pmatrix}, \qquad |z_{1}|^{2} + |z_{2}|^{2} = 1, \label{eq:three_band_frame}
\end{equation}
the normalized negative-energy state can be chosen as \cite{PalumboGoldman2018}
\begin{equation}
|u_{-}\rangle = \frac{1}{\sqrt{2}} \begin{pmatrix} z_{1} \\
z_{2} \\
-1 \end{pmatrix}. \label{eq:three_band_negative_state}
\end{equation}
Defining $a_i=-iq^\dagger\partial_iq$, the unit-round metric of the target satisfies $g^{S^3}_{ij}=g^{\mathrm{hor}}_{ij}+a_ia_j$. The Fubini--Study metric of Eq.~\eqref{eq:three_band_negative_state} is
\begin{equation}
g^Q_{ij}=\frac12g^{\mathrm{hor}}_{ij}+\frac14a_i a_j. \label{eq:three_band_berger_metric}
\end{equation}
Thus, the minimal Stiefel target carries a Berger metric \cite{BrownSusskind2019} rather than the round metric, and its volume element is reduced by a factor of four with respect to the unit round sphere,
\begin{equation}
\sqrt{\det g^Q}=\frac14\sqrt{\det g^{S^3}}. \label{eq:three_band_volume_element}
\end{equation}
The explicit Hopf-coordinate calculation is given in Appendix~\ref{app:three_band_stiefel}. Since $\mathrm{Vol}(S^{3})=2\pi^{2}$, the quantum volume of the Stiefel target is
\begin{equation}
\mathrm{Vol}_{Q} \bigl[ V_{1}(\mathbb{C}^{2}) \bigr] = \frac{\pi^{2}}{2}. \label{eq:three_band_target_volume}
\end{equation}
In the Hopf orientation of Appendix~\ref{app:three_band_stiefel}, the Cartan tensor is $S^{(1)}_{abc}=-(2/\pi^2)\sqrt{\det g^Q}\,\epsilon_{abc}$, and its comass is
\begin{equation}
c_{1} = \frac{2}{\pi^{2}}. \label{eq:three_band_exact_comass}
\end{equation}
The $r=1$ case of Eq.~\eqref{eq:stiefel_general_volume_bound} is therefore
\begin{equation}
V_{g}^{(3)} \geq \frac{\pi^{2}}{2} |\nu_{3}|. \label{eq:three_band_volume_bound}
\end{equation}
Local saturation is automatic on the regular set, since the constrained target is three-dimensional, and a smooth ball-collapse map $T^3\to S^3$ of degree one and fixed Jacobian sign, constructed as in Sec.~\ref{subsec:balanced}, attains the integrated bound. Moreover, disjoint copies of this map realize any integer winding.

The origin of the integer in Eq.~\eqref{eq:three_band_volume_bound} requires an important qualification. Without the chiral constraint, the negative-energy projector is a rank-one projector in a three-dimensional Hilbert space, and it defines a map
\begin{equation}
P_{-}: T^{3} \longrightarrow \mathbb{CP}^{2}. \label{eq:three_band_cp2_map}
\end{equation}
However,
\begin{equation}
\pi_{3}(\mathbb{CP}^{2}) = 0, \label{eq:three_band_cp2_pi3}
\end{equation}
and the contraction can be given directly on the Brillouin torus. In fact, the normalized states $\binom{tq}{-1}/\sqrt{1+t^2}$ deform $|u_-\rangle$ at $t=1$ to a constant at $t=0$, and their projectors remain smooth and can be assigned a fixed spectral gap along the path. Thus, the winding is protected by the chiral and full-rank conditions, which restrict the projector to the Stiefel submanifold of $\mathbb{CP}^2$.

\subsection{Tensor Berry connection and Dixmier--Douady bound}
\label{subsec:gerbe}

The relation $|H_{xyz}|=4\sqrt{\det g}$ was obtained for a three-level tensor monopole in Eq.~(13) of Ref.~\cite{PalumboGoldman2018} and for a three-dimensional chiral lattice model in Eq.~(26) of Ref.~\cite{ZhuZhengZhuPalumbo2021}, while the correspondence between the winding number and the DD invariant, together with non-Abelian tensor connections, was developed in Refs.~\cite{PalumboGoldman2019,Palumbo2021NonAbelianTensor}. Four-dimensional semimetal models also connect tensor monopoles to boundary states and topological responses \cite{ZhuGoldmanPalumbo2020}. Tensor monopoles, which are sources of the tensor (Kalb--Ramond) gauge fields that naturally appear in string theory \cite{PalumboGoldman2018}, have been realized in a superconducting qudit \cite{TanEtAl2021Tensor} and in a nitrogen-vacancy center in diamond \cite{ChenEtAl2022}. Here, the Berger metric identifies the geometric origin of the factor four across the minimal Hermitian Stiefel family, and we now fix the relative sign of the two charges in our conventions.

We fix the chiral-frame gauge in which the last component of $|u_-\rangle$ is real and negative, as in Eq.~\eqref{eq:three_band_negative_state}. The Berry connection and its curvature are
\begin{equation}
A_i=i\langle u_-|\partial_i u_-\rangle=-\frac12a_i,\qquad F_{ij}=\partial_iA_j-\partial_jA_i. \label{eq:gerbe_ordinary_berry_components}
\end{equation}
Following the scalar-field construction in Ref.~\cite{ZhuZhengZhuPalumbo2021}, we use the local real potential
\begin{equation}
\phi=-\frac i2\log\!\left(\prod_{\alpha=1}^{3}u_{-,\alpha}\right),\qquad B_{ij}=\operatorname{Re}(\phi)F_{ij}. \label{eq:gerbe_tensor_potential}
\end{equation}
The logarithm is defined locally where the product of components is nonzero. In Hopf coordinates, $\operatorname{Re}(\phi)=(\psi+\pi)/2$ up to locally constant branch choices. Substituting Eq.~\eqref{eq:gerbe_ordinary_berry_components} therefore gives the tensor Berry curvature
\begin{equation}
\begin{aligned}
H_{ijk}&=\partial_iB_{jk}+\partial_jB_{ki}+\partial_kB_{ij}\\
&=-2(A_iF_{jk}+A_jF_{ki}+A_kF_{ij}),\\
H_{\vartheta\varphi\psi}&=\frac18\sin\vartheta
=4\sqrt{\det g^Q}\,\epsilon_{\vartheta\varphi\psi}.
\end{aligned} \label{eq:gerbe_microscopic_curvature}
\end{equation}
The curvature extends smoothly through the zeros of the component product and, in the indicated Hopf orientation, it equals $H^{\mathrm{can}}=\mathrm{vol}_{S^3}=4\,\mathrm{vol}_Q$ on the target. Under a local band rephasing $|u_-\rangle\mapsto e^{i\lambda}|u_-\rangle$, the scalar potential shifts by $3\lambda/2$, so that $B$ shifts by $3\lambda F/2$ and its derivative by $3\,d\lambda\wedge F/2$. However, the phase-independent coordinates $q_\alpha=-u_{-,\alpha}/u_{-,3}$ recover the same chiral frame from any representative of the occupied line, and regular local potentials for the resulting global curvature are given in Appendix~\ref{app:three_band_stiefel}.

A closed three-form with integral periods in the appropriate units represents the real image of the DD class of a bundle gerbe \cite{Murray1996}, and for unitary groups the basic gerbe provides a geometric realization of the integral Cartan class \cite{MurrayStevenson2008}. We use the tensor-monopole normalization $\int_{S^3}H=2\pi^2$ in the positive Hopf orientation \cite{PalumboGoldman2018,PalumboGoldman2019}, which corresponds to the gerbe curvature $H/\pi$ in the usual $2\pi$ convention. For the completion $U=(n,q)$ used in Eq.~\eqref{eq:stiefel_winding_number}, direct evaluation gives $S^{(1)}=-H/(2\pi^2)$ and hence
\begin{equation}
 \mathrm{DD}=\frac{1}{2\pi^2}\int_{T^3}d^3k\,H_{xyz}=-\nu_3.
 \label{eq:three_band_dd_winding_relation}
\end{equation}
A different choice of winding generator reverses this relative sign, while the tensor connection constructed with Wilson lines in Ref.~\cite{JankowskiSlagerPalumbo2026} uses a different pseudoscalar. Gerbes and higher Berry curvature also appear in other contexts: the DD period enters a proposed effective description of projected density operators for extended objects \cite{PalumboGMP2026}, families of one-dimensional gapped many-body systems support a higher Berry three-form on their parameter space \cite{KapustinSpodyneiko2020}, and families of matrix product states admit a gerbe description \cite{OhyamaRyu2024}. In the present model, instead, $H$ is pulled back from the single-particle Stiefel target to the three-dimensional Brillouin zone, and Eq.~\eqref{eq:gerbe_microscopic_curvature} gives
\begin{equation}
 |H_{xyz}|=4\sqrt{\det g},
 \label{eq:three_band_tensor_metric_relation}
\end{equation}
where the absolute value allows both local orientations. Consequently,
\begin{equation}
 V_g^{(3)}=\frac14\int_{T^3}|H_{xyz}|\,d^3k
 \geq\frac{\pi^2}{2}|\mathrm{DD}|.
 \label{eq:gerbe_dd_volume_bound}
\end{equation}
Equality holds precisely when the DD density has a fixed sign wherever it is nonzero, and both the pointwise identity and the resulting bound rely on the isolated negative-energy projector of the minimal Hermitian chiral family.

Thus, the two chiral families lead to distinct quantum metrics, since conventional class-AIII insulators are governed by the Cartan rank-three tensor on the unitary group, while CSNES systems with a one-state sublattice difference are governed by the Stiefel metric induced by the negative-energy projector.

\section{Joint Euler--Pontryagin bound for real bands}
\label{sec:four_dimensions}

We now consider four-dimensional real bands carrying Euler and first Pontryagin numbers, and we show that two occupied bundles with the same value of one charge can have different minimal quantum volumes when the second charge is specified.

\subsection{Real rank-four occupied projectors}
\label{subsec:real_rank_four}

We consider an oriented real rank-four occupied bundle $E\to X^{4}$, which arises for four occupied real bands. A sufficient band-theory realization is a fixed, momentum-independent antiunitary real structure $C$ acting on the orbital Hilbert space, with
\begin{equation*}
C^{2}=+\mathbf{1},\qquad CP(\mathbf{k})C^{-1}=P(\mathbf{k}),\qquad w_{1}(E)=0.
\end{equation*}
In particular, a combined inversion and time-reversal symmetry with $C^{2}=+\mathbf{1}$ provides such a real structure when its representation is momentum independent \cite{BouhonZhuSlagerPalumbo2024}. In a basis where $C$ acts by complex conjugation, $P(\mathbf{k})$ is real, while $w_{1}(E)=0$ ensures that the occupied bundle is orientable \cite{MilnorStasheff1974}. We require neither a $\mathrm{Spin}(4)$ lift nor vanishing $w_{2}(E)$, and we discuss the rank and spin-lift qualifications in Appendix~\ref{app:real_bundle_scope}. The orthogonal projector alone specifies an unoriented four-plane, and choosing an orientation of $E$ lifts its map into the ordinary Grassmannian to an oriented map, which we denote by $\widetilde P$:
\begin{equation}
\widetilde P: X^{4} \longrightarrow \mathrm{Gr}_{4}^{+} (\mathbb{R}^{4+m}). \label{eq:real_rank_four_projector_map}
\end{equation}
At a reference point of the Grassmannian, tangent vectors are represented by matrices $A\in\mathrm{Hom}(\mathbb{R}^{4},\mathbb{R}^{m})$ with projector metric
\begin{equation}
\langle A,B\rangle = \mathrm{Tr} (A^{T}B), \label{eq:real_grassmannian_metric}
\end{equation}
and the curvature of the universal oriented rank-four bundle, evaluated on tangent vectors $A^a$ and $B^b$, is
\begin{equation}
F_{uv,ab}A^aB^b=(A^TB-B^TA)_{uv}. \label{eq:real_universal_curvature}
\end{equation}
Writing $F_{uv,ij}=(\partial_i x^a)(\partial_j x^b)F_{uv,ab}$ for its momentum-space components, with $u,v$ labeling the four real occupied orbitals, the charges are \cite{MilnorStasheff1974,BouhonZhuSlagerPalumbo2024}
\begin{equation}
\begin{aligned}
\chi_2=\frac1{16\pi^2}\int_{X^4}d^4k\,\epsilon^{ijkl}\bigl(&F_{12,ij}F_{34,kl}
-F_{13,ij}F_{24,kl}\\
&+F_{14,ij}F_{23,kl}\bigr)
\end{aligned}, \label{eq:second_euler_number}
\end{equation}
\begin{equation}
P_1=\frac1{16\pi^2}\int_{X^4}d^4k\,\epsilon^{ijkl}\sum_{u<v}F_{uv,ij}F_{uv,kl}. \label{eq:first_pontryagin_number}
\end{equation}
The Euler and Pontryagin tensors on real Grassmannians belong to the classical theory of characteristic calibrations and volume-minimizing cycles \cite{GluckMorganZiller1989,GluckMackenzieMorgan1995,Gu1998,DadokHarvey1999}, and we use these results with the metric normalization of Eq.~\eqref{eq:real_grassmannian_metric}. We first take $m\geq4$, for which the relevant comasses are attained by explicit tangent four-planes, and denote by $e_{abcd}$ and $p_{abcd}$ the corresponding alternating tensors on the real Grassmannian. In Appendix~\ref{app:euler_pontryagin}, we establish their comasses
\begin{equation}
\|e\|_{\rm c}=\|p\|_{\rm c}=\frac3{4\pi^2}, \label{eq:euler_pontryagin_comass}
\end{equation}
so that the normalized tensors
\begin{equation}
\widehat e_{abcd}=\frac{4\pi^2}{3}e_{abcd},\qquad \widehat p_{abcd}=\frac{4\pi^2}{3}p_{abcd}, \label{eq:normalized_euler_pontryagin_tensors}
\end{equation}
have unit comass. The decomposition
\begin{equation}
\mathfrak{so}(4) \simeq \mathfrak{su}(2)_{+} \oplus \mathfrak{su}(2)_{-} \label{eq:so4_decomposition}
\end{equation}
provides two further invariant rank-four tensors,
\begin{equation}
K^\pm_{abcd}=\pm\widehat e_{abcd}+\frac12\widehat p_{abcd}, \label{eq:real_quaternionic_calibrations}
\end{equation}
which are the fundamental four-forms \cite{Kraines1966} of the two quaternionic structures associated with the self-dual and anti-self-dual parts of the curvature, and which also have unit comass.

For an oriented orthonormal tangent frame $t_s^a$ ($s=1,\ldots,4$), let $x=\widehat e_{abcd}t_1^at_2^bt_3^ct_4^d$ and $y=\widehat p_{abcd}t_1^at_2^bt_3^ct_4^d$. The three unit-comass constraints imply
\begin{equation}
|y| \leq 1, \label{eq:pontryagin_pointwise_constraint}
\end{equation}
\begin{equation}
\left| x+\frac{y}{2} \right| \leq 1, \label{eq:kappa_plus_pointwise_constraint}
\end{equation}
\begin{equation}
\left| -x+\frac{y}{2} \right| \leq 1, \label{eq:kappa_minus_pointwise_constraint}
\end{equation}
so that the image of the set of oriented orthonormal tangent frames under this map is contained in the convex hexagon defined by Eqs.~\eqref{eq:pontryagin_pointwise_constraint}--\eqref{eq:kappa_minus_pointwise_constraint}, whose vertices are $(\pm1,0)$ and $(\pm1/2,\pm1)$. The three inequalities alone do not show that the vertices are attained. However, in Appendix~\ref{app:euler_pontryagin} we exhibit explicit tangent four-planes that realize all six vertices for $m\geq4$, so that the hexagon is exactly the convex hull of the image.

The individual calibration inequalities give
\begin{equation}
V_{g}^{(4)} \geq \frac{4\pi^{2}}{3} |P_{1}|, \label{eq:pontryagin_volume_bound}
\end{equation}
\begin{equation}
V_{g}^{(4)} \geq \frac{4\pi^{2}}{3} \left| \chi_{2} + \frac{P_{1}}{2} \right|, \label{eq:kappa_plus_volume_bound}
\end{equation}
\begin{equation}
V_{g}^{(4)} \geq \frac{4\pi^{2}}{3} \left| -\chi_{2} + \frac{P_{1}}{2} \right|, \label{eq:kappa_minus_volume_bound}
\end{equation}
and, taking the maximum of these three inequalities,
\begin{equation}
V_{g}^{(4)} \geq \frac{4\pi^{2}}{3} \max \left\{ |P_{1}|, \left| \chi_{2} + \frac{P_{1}}{2} \right|, \left| -\chi_{2} + \frac{P_{1}}{2} \right| \right\}. \label{eq:joint_euler_pontryagin_intermediate}
\end{equation}
Using the elementary identity $\max\{|u+v|,|u-v|\}=|u|+|v|$, Eq.~\eqref{eq:joint_euler_pontryagin_intermediate} becomes
\begin{equation}
V_{g}^{(4)} \geq \frac{4\pi^{2}}{3} \max \left\{ |P_{1}|, |\chi_{2}| + \frac{|P_{1}|}{2} \right\}. \label{eq:joint_euler_pontryagin_bound}
\end{equation}
The joint inequality follows from the three constituent calibrations. For $m=4$, the real degree-four homology of $\mathrm{Gr}_4^+(\mathbb R^8)$ has rank three, and its volume-minimizing cycles were determined in Ref.~\cite{GluckMackenzieMorgan1995}. The two-charge hexagon is the projection of the normalized homology mass ball onto the occupied Euler and Pontryagin coordinates, where the complementary Euler number supplies the third coordinate. Moreover, the Grassmannian results in Refs.~\cite{Gu1998,DadokHarvey1999} control the stable Pontryagin comass. Since the hexagon is the convex hull of the image, the comass of any combination $\lambda\widehat e_{abcd}+\mu\widehat p_{abcd}$ equals the support function of the hexagon, and the right-hand side of Eq.~\eqref{eq:joint_euler_pontryagin_bound} is its gauge evaluated at $(4\pi^2/3)(\chi_{2},P_{1})$. As a consequence, for $m\geq4$ Eq.~\eqref{eq:joint_euler_pontryagin_bound} is the strongest bound that can be obtained from any linear combination of the Euler and Pontryagin tensors. The pure Euler inequality
\begin{equation}
V_{g}^{(4)} \geq \frac{4\pi^{2}}{3} |\chi_{2}| \label{eq:four_dimensional_euler_bound}
\end{equation}
is contained in Eq.~\eqref{eq:joint_euler_pontryagin_bound}, since $|\chi_{2}|+|P_{1}|/2\geq|\chi_{2}|$.

Importantly, the joint inequality is strictly stronger than both separate Euler and Pontryagin inequalities whenever $0<|P_{1}|<2|\chi_{2}|$, as follows directly from Eq.~\eqref{eq:joint_euler_pontryagin_bound}. Saturation requires a Bloch map whose tangent four-planes belong to the relevant contact set with a compatible global orientation, and we now provide such a map in a sector where the joint inequality is strictly stronger. We note that the inequality itself constrains the determinant of the quantum metric, while a bound on a particular physical response requires an additional relation between that response and the metric, such as the optical sum rules that relate the integrated metric to absorption \cite{SouzaWilkensMartin2000,OnishiFu2024}.

\subsection{A periodic projector in the mixed sector \texorpdfstring{$(3,2)$}{(3,2)}}
\label{subsec:explicit_real_models}

The joint inequality can be saturated by a periodic real-band projector even when the two characteristic numbers are simultaneously nonzero. We construct such a projector in eight real orbitals, with four occupied bands, using two maps into $\mathrm{Gr}_{4}^{+}(\mathbb{R}^{8})$. Firstly, we consider the oriented hyperplane projector on a unit four-sphere, which, for $n\in S^{4}\subset\mathbb{R}^{5}$, reads
\begin{equation}
P_{\mathrm E}(n)=\bigl(\mathbf{1}_{5}-nn^{T}\bigr)\oplus 0_{3}.
\label{eq:explicit_euler_sphere_projector}
\end{equation}
Its occupied bundle is nothing but the oriented tangent bundle of $S^{4}$, while the induced projector metric is the round unit-sphere metric, $ds_{\mathrm E}^{2}=dn\cdot dn$. The characteristic numbers and quantum volume are therefore
\begin{equation}
(\chi_{2},P_{1})_{\mathrm E}=(2,0),\qquad V_{\mathrm E}=\frac{8\pi^{2}}{3}.
\label{eq:explicit_euler_sphere_data}
\end{equation}

Secondly, we consider the real projector onto a quaternionic line, whose four-sphere is calibrated by the first Pontryagin form \cite{Gu1998,GrossmanGu2001}. We identify $\mathbb{R}^{8}\simeq\mathbb{H}\oplus\mathbb{H}$ and denote by $L(q)$ the $4\times4$ real matrix for left multiplication by $q\in\mathbb H$, so that, in an affine chart of $\mathbb{HP}^{1}\simeq S^{4}$, the projector reads
\begin{equation}
P_{\mathrm H}(q)=\frac{1}{1+|q|^{2}}
\begin{pmatrix}
\mathbf{1}_{4}&L(q)^{T}\\
L(q)&|q|^{2}\mathbf{1}_{4}
\end{pmatrix}.
\label{eq:explicit_hopf_projector}
\end{equation}
Its induced metric is $ds_{\mathrm H}^{2}=4\,dq\cdot dq/(1+|q|^{2})^{2}$, namely the unit round metric on $S^{4}$. Using the quaternionic orientation established in Appendix~\ref{app:euler_pontryagin} and applied to the projector in Appendix~\ref{app:explicit_periodic_real}, the tangent-plane calculation gives $(x,y)=(-1/2,-1)$ and hence
\begin{equation}
(\chi_{2},P_{1})_{\mathrm H}=(-1,-2),\qquad
V_{\mathrm H}=\frac{8\pi^{2}}{3}.
\label{eq:explicit_hopf_data}
\end{equation}
Both statements follow from the displayed projectors, and the calculation is given in Appendix~\ref{app:explicit_periodic_real}.

We now choose two disjoint closed four-balls inside the Brillouin torus. On the first ball, we compose $P_{\mathrm E}$ with a smooth degree-$+1$ map onto $S^{4}$ that is constant near the boundary, while on the second ball we compose $P_{\mathrm H}$ with a smooth degree-$-1$ map onto $S^{4}$, also constant near the boundary. We finally align their constant values at the same oriented four-plane and extend the projector by that value outside the balls, which produces a smooth periodic projector $P(\mathbf k)$ with
\begin{equation}
(\chi_{2},P_{1})=(3,2),\qquad
V_{g}^{(4)}=\frac{16\pi^{2}}{3}.
\label{eq:explicit_periodic_global_data}
\end{equation}
The smooth gluing, orientations and characteristic numbers are verified in Appendix~\ref{app:explicit_periodic_real}. Indeed, the two maps have Jacobians of fixed sign on their regular sets, and their nonzero quantum-volume densities have disjoint supports. More directly, the integral of the unit-comass tensor $K^+_{ijkl}=\widehat e_{ijkl}+\widehat p_{ijkl}/2$ is $\frac{4\pi^{2}}{3}(\chi_2+P_1/2)=16\pi^{2}/3$, equal to the computed quantum volume. Hence, the pointwise calibration inequality is saturated almost everywhere, including across the regions where the differential vanishes. The separate Euler and Pontryagin bounds give $4\pi^{2}$ and $8\pi^{2}/3$, respectively, whereas Eq.~\eqref{eq:joint_euler_pontryagin_bound} gives
\begin{equation}
V_{g}^{(4)}\geq\frac{4\pi^{2}}{3}
\max\{2,3+1\}=\frac{16\pi^{2}}{3},
\label{eq:explicit_periodic_saturation}
\end{equation}
which is reached exactly. The corresponding Hamiltonian $H(\mathbf k)=\mathbf 1_8-2P(\mathbf k)$ has four occupied and four empty states, and its quantum metric vanishes on the open region where the projector is constant. This is compatible with the torus obstruction to an everywhere nondegenerate saturated quaternionic band geometry found in Ref.~\cite{HwangYuCho2026}, since the present equality concerns the integrated quantum volume.

\subsection{Global saturation for spin-compatible charge pairs}
\label{subsec:spin_pair_saturation}

Let $(\chi_2,P_1)$ be any pair for which
\begin{equation}
 \nu_+=\frac{P_1+2\chi_2}{4},\qquad
 \nu_-=\frac{P_1-2\chi_2}{4}
 \label{eq:spin_charge_coordinates}
\end{equation}
are integers. These are the integrality conditions for the two characteristic numbers of a spin occupied bundle, with the half-spin conventions in Appendix~\ref{app:real_bundle_scope}. With $V_0=8\pi^2/3$, Eq.~\eqref{eq:joint_euler_pontryagin_bound} becomes
\begin{equation}
 \frac{V_g^{(4)}}{V_0}\geq \max\{\,|\nu_++\nu_-|,|\nu_+|,|\nu_-|\,\}.
 \label{eq:spin_lattice_volume}
\end{equation}
For every such pair, there exists a smooth periodic eight-band projector on $T^4$ with $w_2(E)=0$ that attains Eq.~\eqref{eq:spin_lattice_volume}.

To see this, we express the sphere charges in the $(\nu_+,\nu_-)$ coordinates. The tangent-sphere map gives $(1,-1)$, the quaternionic sphere with reversed degree gives $(1,0)$, and reversing its occupied orientation gives $(0,1)$, while degree reversal gives each negative pair. Each sphere contributes exactly $V_0$, and their boundary values can be aligned at a common oriented four-plane, as shown in Appendix~\ref{app:explicit_periodic_real}.

If the two integers have the same sign, we use $|\nu_+|$ and $|\nu_-|$ copies of the corresponding signed coordinate spheres, with total number $|\nu_++\nu_-|$. For opposite signs, we use $\min(|\nu_+|,|\nu_-|)$ copies of the appropriately oriented $(1,-1)$ sphere and coordinate spheres for the remainder, with total number $\max(|\nu_+|,|\nu_-|)$. A zero coordinate requires one kind of sphere, and the origin is realized by a constant projector. In every case, the count equals the right-hand side of Eq.~\eqref{eq:spin_lattice_volume}, and placing the spheres on disjoint balls adds their charges and volumes. Finally, the resulting map factors through a wedge of four-spheres, whose second cohomology with $\mathbb Z_2$ coefficients vanishes, so that $w_2(E)=0$.

This proves that the bound is attained for the prescribed occupied charge pair, while the complementary Euler number takes the value produced by the chosen spheres. Moreover, smooth Fourier approximation makes the same volume the infimum among gapped finite-range Hamiltonians with those charges and a spin occupied bundle (see Appendix~\ref{app:explicit_periodic_real}).

\section{Conclusions and outlook}
\label{sec:discussion}

We have used calibrated geometry to derive bounds on the quantum volume of topological bands in three and four dimensions. In the minimal three-band chiral model, the occupied projectors form a Berger sphere whose volume form is proportional to the tensor Berry curvature. This identifies the geometric origin of the curvature--metric relation found in earlier tensor-monopole models \cite{PalumboGoldman2018,ZhuZhengZhuPalumbo2021}. The Dixmier--Douady invariant bounds the quantum volume, and the bound is saturated precisely when the tensor Berry curvature density has a fixed sign across the Brillouin zone.\\
For chiral systems with equal sublattices, the winding bound extends from Dirac Hamiltonians \cite{MeraZhangGoldman2022} to general gapped multiband Hamiltonians with the same coefficient. When one sublattice has one additional orbital, the coefficient depends on the number of occupied bands. It remains open whether periodic Hamiltonians attain this bound beyond the minimal three-band model.\\
In four dimensions, we have derived a joint bound in terms of the second Euler and first Pontryagin numbers of an oriented real rank-four occupied bundle. In sectors where both charges are nonzero, the joint constraint can require a larger quantum volume than either separate bound predicts. We have constructed smooth periodic projectors that attain the joint bound for every pair of charges compatible with a spin lift of the occupied bundle. \\
More generally, calibrated geometry provides a framework for deriving quantum geometric bounds across symmetry classes and dimensions. A natural next step is to identify the characteristic forms that constrain the quantum volume in other classes and to construct lattice models that attain the corresponding bounds. 

\begin{acknowledgments}
This work was financed through national funds by FCT---Funda\c{c}\~ao para a Ci\^encia e a Tecnologia, I.P., in the framework of the project UID/04564/2025, with DOI identifier 10.54499/UID/04564/2025.
\end{acknowledgments}

\section*{AI use disclosure}
Claude Opus 5.5 (Anthropic) and ChatGPT 6 (OpenAI) were used for revision and algebraic checks. Their suggestions were assessed against the derivations presented in the manuscript and explicit model calculations. The author retains responsibility for independently verifying the final scientific claims and for approving the manuscript.

\appendix

\section{Cartan rank-three tensor and the conventional class-AIII bound}
\label{app:cartan_calibration}

In this Appendix, we derive the normalization of the Cartan rank-three tensor used for conventional equal-sublattice three-dimensional chiral insulators and the coefficient of the bound in Eq.~\eqref{eq:aiii_balanced_volume_bound}. For the flattened conventional class-AIII Hamiltonian, the off-diagonal block defines a unitary matrix $q\in U(n)$, whose tangent vectors at the identity are anti-Hermitian matrices, $X^{\dagger}=-X$. The quantum metric induced by the occupied projector reads
\begin{equation}
\langle X,Y\rangle_{Q} = -\frac{1}{4} \mathrm{Tr} (XY), \label{eq:appendix_cartan_metric}
\end{equation}
with norm
\begin{equation}
\|X\|_{Q}^{2} = -\frac{1}{4} \mathrm{Tr} (X^{2}). \label{eq:appendix_cartan_qnorm}
\end{equation}
Since the Frobenius norm of an anti-Hermitian matrix satisfies $\|X\|_{F}^{2}=\mathrm{Tr}(X^{\dagger}X)=-\mathrm{Tr}(X^{2})$, one has
\begin{equation}
\|X\|_{Q} = \frac{1}{2} \|X\|_{F}. \label{eq:appendix_cartan_norm_relation}
\end{equation}
The canonical Cartan tensor $C_{abc}$, evaluated on tangent vectors $X^a,Y^b,Z^c$, has the value
\begin{equation}
C_{abc}X^aY^bZ^c=\frac1{8\pi^2}\operatorname{Tr}\bigl(X[Y,Z]\bigr), \label{eq:appendix_cartan_evaluation}
\end{equation}
which, by Eq.~\eqref{eq:appendix_cartan_metric}, can also be written as
\begin{equation}
C_{abc}X^aY^bZ^c=-\frac1{2\pi^2}\langle X,[Y,Z]\rangle_Q. \label{eq:appendix_cartan_inner_product}
\end{equation}

We now determine the comass $c_{\mathrm AIII}$ of $C_{abc}$. For $X,Y,Z$ orthonormal with respect to the quantum metric, Eq.~\eqref{eq:appendix_cartan_norm_relation} gives
\begin{equation}
\|X\|_{F} = \|Y\|_{F} = \|Z\|_{F} = 2. \label{eq:appendix_cartan_frobenius_unit}
\end{equation}
Since $Y$ is anti-Hermitian, it can be diagonalized by a unitary transformation, $Y=i\,\mathrm{diag}(y_{1},\ldots,y_{n})$ with $y_{j}\in\mathbb{R}$, and in this basis $[Y,Z]_{jk}=i(y_{j}-y_{k})Z_{jk}$, so that
\begin{equation}
\|[Y,Z]\|_{F}^{2} = \sum_{j,k} (y_{j}-y_{k})^{2} |Z_{jk}|^{2}. \label{eq:appendix_commutator_frobenius}
\end{equation}
Using $(y_{j}-y_{k})^{2}\leq2(y_{j}^{2}+y_{k}^{2})\leq2\sum_{\ell}y_{\ell}^{2}$, Eq.~\eqref{eq:appendix_commutator_frobenius} gives
\begin{equation}
\|[Y,Z]\|_{F}^{2} \leq 2 \|Y\|_{F}^{2} \|Z\|_{F}^{2}, \label{eq:appendix_commutator_bound}
\end{equation}
which holds for any anti-Hermitian $Y$ and any matrix $Z$. For unit vectors, Eq.~\eqref{eq:appendix_cartan_frobenius_unit} yields $\|[Y,Z]\|_{F}\leq4\sqrt{2}$, namely
\begin{equation}
\|[Y,Z]\|_{Q} \leq 2\sqrt{2}. \label{eq:appendix_commutator_qbound}
\end{equation}
The Cauchy--Schwarz inequality applied to Eq.~\eqref{eq:appendix_cartan_inner_product} then gives
\begin{equation}
|C_{abc}X^aY^bZ^c|\leq\frac1{2\pi^2}\|X\|_Q\|[Y,Z]\|_Q\leq\frac{\sqrt2}{\pi^2}, \label{eq:appendix_cartan_upper_bound}
\end{equation}
which proves $c_{\mathrm AIII}\leq\sqrt2/\pi^2$.

The bound is attained by an embedded $SU(2)$ subalgebra. Denoting by $\sigma_{a}$ the Pauli matrices, we define
\begin{equation}
T_{a} = \sqrt{2}\,i\sigma_{a} \oplus 0_{n-2}, \qquad a=1,2,3, \label{eq:appendix_cartan_su2_generators}
\end{equation}
where the second block is absent for $n=2$. From Eq.~\eqref{eq:appendix_cartan_metric}, one finds
\begin{equation}
\langle T_{a},T_{b}\rangle_{Q} = \delta_{ab}, \label{eq:appendix_cartan_su2_orthonormal}
\end{equation}
while the commutation relations give $[T_{2},T_{3}]=-2\sqrt{2}\,T_{1}$, up to an overall orientation convention. Substitution into Eq.~\eqref{eq:appendix_cartan_evaluation} gives
\begin{equation}
|C_{abc}T_1^aT_2^bT_3^c|=\frac{\sqrt2}{\pi^2}, \label{eq:appendix_cartan_saturation}
\end{equation}
and, combining Eqs.~\eqref{eq:appendix_cartan_upper_bound} and \eqref{eq:appendix_cartan_saturation}, we obtain
\begin{equation}
c_{\mathrm AIII}=\frac{\sqrt2}{\pi^2}. \label{eq:appendix_cartan_exact_comass}
\end{equation}
The generators in Eq.~\eqref{eq:appendix_cartan_su2_generators} span the Lie algebra of an embedded $SU(2)$ subgroup, and highest-root subgroups give the classical Cartan maximizers \cite{Tasaki1985,Hitchin2023}, whose normalization for the projector metric is fixed by Eq.~\eqref{eq:appendix_cartan_exact_comass}. Since $\nu_3=(1/6)\int_{T^3}d^3k\,\epsilon^{ijk}C_{ijk}$, the calibration inequality gives
\begin{equation}
V_g^{\mathrm{even}}\geq\frac{|\nu_3|}{c_{\mathrm AIII}}=\frac{\pi^2}{\sqrt2}|\nu_3|, \label{eq:appendix_cartan_volume_bound}
\end{equation}
which reproduces Eq.~\eqref{eq:aiii_balanced_volume_bound}.

\section{Three-band Stiefel geometry and Dixmier--Douady curvature}
\label{app:three_band_stiefel}

In this Appendix, we derive the quantum metric of the minimal three-band CSNES model and fix the normalization of its degree-three characteristic tensor, showing that the Stiefel target is a Berger sphere of quantum volume $\pi^{2}/2$ and that the normalized rank-three tensor has comass $2/\pi^{2}$. For $r=1$, the normalized Stiefel frame is a complex two-component vector
\begin{equation}
q = \begin{pmatrix} z_{1} \\
z_{2} \end{pmatrix}, \qquad |z_{1}|^{2} + |z_{2}|^{2} = 1, \label{eq:appendix_three_band_frame}
\end{equation}
namely $q\in S^{3}$, and the normalized negative-energy state of the flattened three-band Hamiltonian can be chosen as
\begin{equation}
|u_{-}\rangle = \frac{1}{\sqrt{2}} \begin{pmatrix} z_{1} \\
z_{2} \\
-1 \end{pmatrix}. \label{eq:appendix_three_band_state}
\end{equation}
The Fubini--Study metric of a normalized state is
\begin{equation}
g^Q_{ij}=\operatorname{Re}\!\left[\langle\partial_i u_-|\partial_j u_-\rangle-\langle\partial_i u_-|u_-\rangle\langle u_-|\partial_j u_-\rangle\right], \label{eq:appendix_fs_line_element}
\end{equation}
and Eq.~\eqref{eq:appendix_three_band_state} gives $\langle\partial_i u_-|\partial_j u_-\rangle=\frac12\partial_iq^\dagger\partial_jq$ and $\langle u_-|\partial_i u_-\rangle=\frac12q^\dagger\partial_iq$. Since $q^\dagger\partial_iq$ is imaginary, define
\begin{equation}
a_i=-iq^\dagger\partial_iq, \label{eq:appendix_hopf_one_form}
\end{equation}
so that Eq.~\eqref{eq:appendix_fs_line_element} gives
\begin{equation}
g^Q_{ij}=\frac12\operatorname{Re}(\partial_iq^\dagger\partial_jq)-\frac14a_ia_j. \label{eq:appendix_three_band_metric_intermediate}
\end{equation}
The unit-round metric of the target decomposes along the Hopf fiber as
\begin{equation}
g^{S^3}_{ij}=g^{\mathrm{hor}}_{ij}+a_i a_j, \label{eq:appendix_hopf_metric_decomposition}
\end{equation}
and Eqs.~\eqref{eq:appendix_three_band_metric_intermediate} and \eqref{eq:appendix_hopf_metric_decomposition} give
\begin{equation}
g^Q_{ij}=\frac12g^{\mathrm{hor}}_{ij}+\frac14a_i a_j. \label{eq:appendix_berger_metric}
\end{equation}
The horizontal directions are thus rescaled by a factor $1/2$ at the level of the metric and the Hopf-fiber direction by a factor $1/4$, which defines a Berger metric on $S^{3}$.

The result becomes explicit in Hopf coordinates, $z_{1}=\cos(\vartheta/2)\exp[i(\psi+\varphi)/2]$ and $z_{2}=\sin(\vartheta/2)\exp[i(\psi-\varphi)/2]$, with $0\leq\vartheta\leq\pi$, $0\leq\varphi<2\pi$ and $0\leq\psi<4\pi$. The connection components in Eq.~\eqref{eq:appendix_hopf_one_form} are
\begin{equation}
a_\vartheta=0,\quad a_\varphi=\frac12\cos\vartheta,\quad a_\psi=\frac12, \label{eq:appendix_hopf_coordinate_form}
\end{equation}
and the nonzero components of the unit-round metric are
\begin{equation}
g^{S^3}_{\vartheta\vartheta}=\frac14,\quad
g^{S^3}_{\varphi\varphi}=\frac14,\quad
g^{S^3}_{\psi\psi}=\frac14,\quad
g^{S^3}_{\varphi\psi}=\frac14\cos\vartheta, \label{eq:appendix_round_s3_metric}
\end{equation}
so that Eq.~\eqref{eq:appendix_berger_metric} gives
\begin{equation}
\begin{aligned}
g^Q_{\vartheta\vartheta}&=\frac18, & g^Q_{\psi\psi}&=\frac1{16},\\
g^Q_{\varphi\varphi}&=\frac{1+\sin^2\vartheta}{16}, &
g^Q_{\varphi\psi}&=\frac{\cos\vartheta}{16}.
\end{aligned} \label{eq:appendix_berger_coordinates}
\end{equation}
The unit-round volume density in these coordinates is
\begin{equation}
\sqrt{\det g^{S^3}}=\frac18\sin\vartheta, \label{eq:appendix_round_volume_form}
\end{equation}
and the rescaling in Eq.~\eqref{eq:appendix_berger_metric} changes the volume element by the factor $\sqrt{(1/2)(1/2)(1/4)}=1/4$, which gives
\begin{equation}
\sqrt{\det g^Q}=\frac14\sqrt{\det g^{S^3}}=\frac1{32}\sin\vartheta. \label{eq:appendix_quantum_volume_form}
\end{equation}
Since the volume of the unit three-sphere is $2\pi^{2}$, the total quantum volume of the minimal Stiefel target is
\begin{equation}
\mathrm{Vol}_{Q} \bigl[ V_{1}(\mathbb{C}^{2}) \bigr] = \frac{1}{4} \mathrm{Vol}(S^{3}) = \frac{\pi^{2}}{2}. \label{eq:appendix_three_band_total_volume}
\end{equation}

To fix the sign of the Cartan generator in the coordinates above, we use the determinant-one completion of $q$,
\begin{equation}
 U=\begin{pmatrix}\bar z_2&z_1\\-\bar z_1&z_2\end{pmatrix}.
 \label{eq:appendix_hopf_completion}
\end{equation}
With $\theta_i=U^\dagger\partial_iU$, direct multiplication gives
\begin{equation}
 \mathrm{Tr}\bigl(\theta_\vartheta[\theta_\varphi,\theta_\psi]\bigr)
 =-\tfrac12\sin\vartheta .
 \label{eq:appendix_hopf_cartan_sign}
\end{equation}
With $d\vartheta\wedge d\varphi\wedge d\psi$ positive, the winding and gerbe forms on the target therefore satisfy
\begin{align}
 S^{(1)}&=-\frac{\mathrm{vol}_{S^3}}{2\pi^2}
          =-\frac{2}{\pi^2}\,\mathrm{vol}_Q,\label{eq:appendix_normalized_three_form}\\
 H^{\rm can}&=\mathrm{vol}_{S^3}=4\,\mathrm{vol}_Q
             =-2\pi^2 S^{(1)}.\label{eq:appendix_h_volume_relation}
\end{align}
The comass of the signed winding form is $2/\pi^2$, and the Hopf-oriented identity map has $\mathrm{DD}=+1$ and $\nu_3=-1$, so that pullback by any chiral map $q:T^3\to S^3$ gives
\begin{equation}
 \mathrm{DD}=-\nu_3,\qquad |H_{xyz}|=4\sqrt{\det g}.
 \label{eq:appendix_dd_degree_relation}
\end{equation}
The last identity also holds at critical momenta, where both sides vanish, and its integration gives Eq.~\eqref{eq:gerbe_dd_volume_bound}.

\subsection{Microscopic tensor Berry connection and local gerbe potentials}
\label{app:gerbe_microscopic}

To verify the microscopic tensor Berry curvature independently, we use the eigenstate in Eq.~\eqref{eq:three_band_negative_state} and the Hopf coordinates introduced above. The product of the three components is
\begin{equation}
 \prod_{\alpha=1}^{3}u_{-,\alpha}
 =-\frac{\sin\vartheta}{2^{5/2}}e^{i\psi},
 \label{eq:appendix_gerbe_component_product}
\end{equation}
so that the real part of the logarithmic scalar in Eq.~\eqref{eq:gerbe_tensor_potential} is $(\psi+\pi)/2$ on a local branch. The nonzero Berry connection and curvature components are
\begin{equation}
A_\vartheta=0,\quad A_\varphi=-\frac14\cos\vartheta,\quad
A_\psi=-\frac14,\qquad F_{\vartheta\varphi}=\frac14\sin\vartheta. \label{eq:appendix_gerbe_berry_explicit}
\end{equation}
It follows that
\begin{equation}
H_{\vartheta\varphi\psi}=\partial_\psi\operatorname{Re}(\phi)\,F_{\vartheta\varphi}
=\frac18\sin\vartheta=4\sqrt{\det g^Q}. \label{eq:appendix_gerbe_direct_check}
\end{equation}
Although the logarithm becomes singular at $\sin\vartheta=0$, the curvature on the right-hand side extends smoothly. In particular, one may choose regular local representatives near the two poles,
\begin{equation}
B^N_{\varphi\psi}=\frac18(1-\cos\vartheta),\qquad
B^S_{\varphi\psi}=-\frac18(1+\cos\vartheta), \label{eq:appendix_gerbe_patch_potentials}
\end{equation}
which satisfy $H_{ijk}=3\partial_{[i}B^{N}_{jk]}=3\partial_{[i}B^{S}_{jk]}$ and differ by a locally exact gauge transformation on a contractible refinement of their overlap. Both choices reproduce the curvature of the scalar-field construction, while a globally smooth $B_{ij}$ is obstructed when $\mathrm{DD}\ne0$.

In the Hopf orientation the curvature integral is $2\pi^2$, consistent with Eqs.~\eqref{eq:three_band_dd_winding_relation} and \eqref{eq:appendix_h_volume_relation}.

\section{Exact comass of the Stiefel winding form}
\label{app:higher_rank_stiefel}

We use the completion $U=(n,q)\in SU(r+1)$ and identify a tangent vector, by left translation, with its Maurer--Cartan matrix
\begin{equation}
 X=\begin{pmatrix}-\mathrm{Tr}B&w\\-w^\dagger&B\end{pmatrix},
 \qquad B^\dagger=-B .
 \label{eq:appendix_stiefel_tangent_matrix}
\end{equation}
Here, $dq=qB+nw$, and in differentiating the negative-energy projector we use $d(qq^\dagger)=nwq^\dagger+qw^\dagger n^\dagger$, so that substitution in Eq.~\eqref{eq:projector_quantum_metric} gives
\begin{equation}
 \|X\|_Q^2=\tfrac14\mathrm{Tr}(B^\dagger B)+\tfrac12 ww^\dagger .
 \label{eq:appendix_stiefel_tangent_norm}
\end{equation}
For the bi-invariant inner product $h(X,Y)=-\mathrm{Tr}(XY)/4$,
\begin{equation}
 h(X,X)-\|X\|_Q^2=\tfrac14|\mathrm{Tr}B|^2 .
 \label{eq:appendix_stiefel_rank_one}
\end{equation}
Both metrics are left invariant, so it suffices to compute the comass at the identity.

\subsection{An upper bound for any tangent three-plane}
Let
\begin{equation}
 T=\frac{2i}{\sqrt{r(r+1)}}\,\mathrm{diag}(r,-1,\ldots,-1).
 \label{eq:appendix_stiefel_exceptional_direction}
\end{equation}
This vector is $h$-unit with $g_Q(T,T)=1/(r+1)$, and its $h$-orthogonal complement consists of the matrices with $\mathrm{Tr}B=0$. Equation~\eqref{eq:appendix_stiefel_rank_one} and polarization show that the two metrics agree there and that the splitting is orthogonal for both, so that the covector $h(W,\cdot)$ has squared dual norm
\begin{equation}
 \|h(W,\cdot)\|_{Q,*}^2=\|W\|_h^2+r\,h(W,T)^2.
 \label{eq:appendix_stiefel_dual_norm}
\end{equation}

Every three-plane contains two $g_Q$-orthonormal vectors $Y,Z$ in $T^{\perp_h}$, which are also $h$-orthonormal. We put $W=[Y,Z]$, so that the commutator estimate in Eq.~\eqref{eq:appendix_commutator_qbound} for the bi-invariant metric gives $\|W\|_h\leq2\sqrt2$, while the other term in Eq.~\eqref{eq:appendix_stiefel_dual_norm} is bounded by
\begin{equation}
 |h(T,W)|=|h([T,Y],Z)|\leq 2\sqrt{(r+1)/r}.
 \label{eq:appendix_stiefel_gap}
\end{equation}
Indeed, $\mathrm{ad}_T$ acts on each off-diagonal matrix entry by the corresponding eigenvalue difference of $T$, so that its operator norm for $h$ is $2(r+1)/\sqrt{r(r+1)}$.

We complete $Y,Z$ by a $g_Q$-unit vector $X$ in the plane and, since $S^{(r)}(X,Y,Z)=-h(X,W)/(2\pi^2)$, duality gives
\begin{align}
 |S^{(r)}(X,Y,Z)|^2
 &\leq\frac{\|W\|_h^2+r\,h(T,W)^2}{4\pi^4}\nonumber\\
 &\leq\frac{8+4(r+1)}{4\pi^4}=\frac{r+3}{\pi^4}.
 \label{eq:appendix_stiefel_sharp_upper}
\end{align}

\subsection{A maximizing frame}
Denoting by $E_{ab}$ the matrix units with indices $0,\ldots,r$, we take
\begin{align}
 X_1&=\sqrt2\,i(E_{01}+E_{10}),\nonumber\\
 X_2&=\sqrt2(E_{01}-E_{10}),\nonumber\\
 X_3&=\frac{2i}{\sqrt{r+3}}\,\mathrm{diag}(r+1,-2,-1,\ldots,-1).
 \label{eq:appendix_stiefel_test_triple}
\end{align}
The first two vectors have $B=0$ and $ww^\dagger=2$, while the third has $w=0$ and $\mathrm{Tr}(B^\dagger B)=4$, so that Eq.~\eqref{eq:appendix_stiefel_tangent_norm} gives a $g_Q$-orthonormal triple. For a diagonal test vector $X$ with $B=i\,\mathrm{diag}(b_1,\ldots,b_r)$, direct multiplication gives
\begin{equation}
 \mathrm{Tr}(X_1[X_2,X])=-4(2b_1+b_2+\cdots+b_r).
 \label{eq:appendix_stiefel_test_trace}
\end{equation}
Inserting $X=X_3$ yields $8\sqrt{r+3}$, hence $S^{(r)}(X_1,X_2,X_3)=\sqrt{r+3}/\pi^2$, which attains Eq.~\eqref{eq:appendix_stiefel_sharp_upper} and proves Eq.~\eqref{eq:stiefel_general_volume_bound} for all $r\geq1$.

\section{Euler--Pontryagin calibrations for real rank-four bundles}
\label{app:euler_pontryagin}

In this Appendix, we derive the normalization of the characteristic rank-four tensors of an oriented real rank-four occupied bundle and establish the joint Euler--Pontryagin bound. The pointwise geometry of the Pontryagin tensor on real Grassmannians belongs to the classical theory of calibrated submanifolds and volume-minimizing cycles \cite{GluckMackenzieMorgan1995,Gu1998,DadokHarvey1999}, which we adapt to the metric normalization induced by the Bloch projector.

\subsection{Real Grassmannian geometry}

At a reference oriented four-plane of $\mathrm{Gr}_{4}^{+}(\mathbb{R}^{4+m})$, a tangent vector is represented by $A\in\mathrm{Hom}(\mathbb{R}^{4},\mathbb{R}^{m})$, and the metric induced by the real projector reads
\begin{equation}
\langle A,B\rangle_{Q} = \mathrm{Tr}(A^{T}B). \label{eq:appendix_real_projector_metric}
\end{equation}
For tangent vectors $A$ and $B$, the curvature of the universal oriented rank-four bundle is
\begin{equation}
F_{uv,ab}A^aB^b\equiv F_{uv}(A,B)=(A^TB-B^TA)_{uv}. \label{eq:appendix_real_curvature_matrix}
\end{equation}
Denoting by $F_{uv,ij}$ the curvature components on four arbitrary tangent vectors, with $u,v=1,\ldots,4$ labeling occupied real orbitals, the alternating characteristic tensors are
\begin{equation}
e_{ijkl}=\frac6{4\pi^2}\bigl(F_{12,[ij}F_{34,kl]}-F_{13,[ij}F_{24,kl]}+F_{14,[ij}F_{23,kl]}\bigr), \label{eq:appendix_euler_form}
\end{equation}
and
\begin{equation}
p_{ijkl}=\frac6{4\pi^2}\sum_{u<v}F_{uv,[ij}F_{uv,kl]}, \label{eq:appendix_pontryagin_form}
\end{equation}
whose integrated charge densities are
\begin{equation}
\chi_2=\frac1{24}\int_{X^4}d^4k\,\epsilon^{ijkl}e_{ijkl},\quad P_1=\frac1{24}\int_{X^4}d^4k\,\epsilon^{ijkl}p_{ijkl}. \label{eq:appendix_real_characteristic_numbers}
\end{equation}
For the comass calculation, define the unnormalized tensors
\begin{equation}
E^{(0)}_{ijkl}=6\bigl(F_{12,[ij}F_{34,kl]}-F_{13,[ij}F_{24,kl]}+F_{14,[ij}F_{23,kl]}\bigr), \label{eq:appendix_unnormalized_euler}
\end{equation}
and
\begin{equation}
P^{(0)}_{ijkl}=6\sum_{u<v}F_{uv,[ij}F_{uv,kl]}, \label{eq:appendix_unnormalized_pontryagin}
\end{equation}
so that
\begin{equation}
e_{ijkl}=\frac{E^{(0)}_{ijkl}}{4\pi^2},\qquad p_{ijkl}=\frac{P^{(0)}_{ijkl}}{4\pi^2}. \label{eq:appendix_characteristic_normalization}
\end{equation}

\subsection{Normalization of the Pontryagin calibration}

Given tangent vectors $A_{1},\ldots,A_{4}$, we write $F_{ij}=F(A_{i},A_{j})$, and we recall that, for $X,Y\in\mathfrak{so}(4)$,
\begin{equation}
\sum_{u<v} X_{uv}Y_{uv} = -\frac{1}{2} \mathrm{Tr}(XY). \label{eq:appendix_so4_trace_identity}
\end{equation}
With the component normalization of Eq.~\eqref{eq:appendix_unnormalized_pontryagin}, the tensor is twice the algebraic Pontryagin tensor $P^{\mathrm{alg}}_{ijkl}$ used in the calibration literature:
\begin{equation}
P^{(0)}_{ijkl}=2P^{\mathrm{alg}}_{ijkl}. \label{eq:appendix_pontryagin_convention_relation}
\end{equation}
For the Hilbert--Schmidt tangent metric in Eq.~\eqref{eq:appendix_real_projector_metric} and complementary rank $m\geq4$, the classical comass result in the stable real Grassmannian is \cite{GluckMackenzieMorgan1995,Gu1998,DadokHarvey1999}
\begin{equation}
\|P^{\mathrm{alg}}\|_{\rm c}=\frac32, \label{eq:appendix_classical_pontryagin_comass}
\end{equation}
and Eq.~\eqref{eq:appendix_pontryagin_convention_relation} gives
\begin{equation}
\|P^{(0)}\|_{\rm c}=3, \label{eq:appendix_unnormalized_pontryagin_comass}
\end{equation}
namely
\begin{equation}
\|p\|_{\rm c}=\frac3{4\pi^2}. \label{eq:appendix_pontryagin_comass}
\end{equation}
The value $P^{(0)}_{abcd}u_1^au_2^bu_3^cu_4^d=\pm3$ is attained by the quaternionic tangent planes constructed analytically in Sec.~\ref{subsec:app_pointwise}. Defining
\begin{equation}
\widehat p_{abcd}=\frac{4\pi^2}{3}p_{abcd}, \label{eq:appendix_normalized_pontryagin}
\end{equation}
it follows that
\begin{equation}
\|\widehat p\|_{\rm c}=1. \label{eq:appendix_normalized_pontryagin_comass}
\end{equation}

\subsection{Quaternionic decompositions and fundamental four-forms}

The oriented four-dimensional fiber has the Lie-algebra decomposition
\begin{equation}
\mathfrak{so}(4) \simeq \mathfrak{su}(2)_{+} \oplus \mathfrak{su}(2)_{-}, \label{eq:appendix_so4_decomposition}
\end{equation}
and we introduce the self-dual curvature tensors $\omega^+_{1,ij}=F_{12,ij}+F_{34,ij}$, $\omega^+_{2,ij}=F_{13,ij}-F_{24,ij}$ and $\omega^+_{3,ij}=F_{14,ij}+F_{23,ij}$, together with the anti-self-dual components $\omega^-_{1,ij}=F_{12,ij}-F_{34,ij}$, $\omega^-_{2,ij}=F_{13,ij}+F_{24,ij}$ and $\omega^-_{3,ij}=F_{14,ij}-F_{23,ij}$. Direct antisymmetrization gives
\begin{equation}
6\sum_{a=1}^3\omega^+_{a,[ij}\omega^+_{a,kl]}=P^{(0)}_{ijkl}+2E^{(0)}_{ijkl}, \label{eq:appendix_self_dual_identity}
\end{equation}
\begin{equation}
6\sum_{a=1}^3\omega^-_{a,[ij}\omega^-_{a,kl]}=P^{(0)}_{ijkl}-2E^{(0)}_{ijkl}. \label{eq:appendix_anti_self_dual_identity}
\end{equation}
Define
\begin{equation}
\widehat e_{abcd}=\frac{4\pi^2}{3}e_{abcd}. \label{eq:appendix_normalized_euler}
\end{equation}
Eq.~\eqref{eq:appendix_characteristic_normalization} gives $\widehat e_{abcd}=E^{(0)}_{abcd}/3$ and $\widehat p_{abcd}=P^{(0)}_{abcd}/3$, and the two combinations
\begin{equation}
K^\pm_{abcd}=\pm\widehat e_{abcd}+\frac12\widehat p_{abcd}, \label{eq:appendix_real_kappa_tensors}
\end{equation}
can be written as
\begin{equation}
K^+_{ijkl}=\sum_{a=1}^3\omega^+_{a,[ij}\omega^+_{a,kl]}, \label{eq:appendix_kappa_plus_kraines}
\end{equation}
\begin{equation}
K^-_{ijkl}=\sum_{a=1}^3\omega^-_{a,[ij}\omega^-_{a,kl]}. \label{eq:appendix_kappa_minus_kraines}
\end{equation}
The triples $\omega^+_{a,ij}$ and $\omega^-_{a,ij}$ are the antisymmetric K\"ahler tensors of the two quaternionic structures that act on $\mathrm{Hom}(\mathbb{R}^{4},\mathbb{R}^{m})\simeq\mathbb{R}^{m}\otimes\mathbb{H}$ by right multiplication with self-dual and anti-self-dual complex structures of $\mathbb{R}^{4}$, so that Eqs.~\eqref{eq:appendix_kappa_plus_kraines} and \eqref{eq:appendix_kappa_minus_kraines} are the corresponding fundamental four-forms \cite{Kraines1966}. The quaternionic calibration inequality \cite{HarveyLawson1982} gives unit comass for these four-forms in our normalization, hence
\begin{equation}
\|K^+\|_{\rm c}=\|K^-\|_{\rm c}=1. \label{eq:appendix_real_kappa_comass}
\end{equation}

\subsection{Normalization of the Euler tensor}

The normalized Euler tensor is the difference of the quaternionic calibration tensors,
\begin{equation}
\widehat e_{abcd}=\frac12(K^+_{abcd}-K^-_{abcd}), \label{eq:appendix_euler_from_kappa}
\end{equation}
and the triangle inequality for the comass gives
\begin{equation}
\|\widehat e\|_{\rm c}\leq\frac12(\|K^+\|_{\rm c}+\|K^-\|_{\rm c})=1. \label{eq:appendix_euler_comass_upper}
\end{equation}
The upper bound is attained explicitly. Given a unit vector $w\in\mathbb{R}^{m}$ and an oriented orthonormal basis $e_{1},\ldots,e_{4}$ of $\mathbb{R}^{4}$, we define
\begin{equation}
A_{i} = w e_{i}^{T}, \qquad i=1,\ldots,4, \label{eq:appendix_euler_test_plane}
\end{equation}
which satisfy $\langle A_{i},A_{j}\rangle_{Q}=\delta_{ij}$ and therefore span an oriented unit tangent four-plane. From Eq.~\eqref{eq:appendix_real_curvature_matrix}, $F(A_{i},A_{j})=e_{i}e_{j}^{T}-e_{j}e_{i}^{T}$, and the Euler tensor evaluates to
\begin{equation}
E^{(0)}_{abcd}A_1^aA_2^bA_3^cA_4^d=3, \label{eq:appendix_euler_test_value}
\end{equation}
namely $\widehat e_{abcd}A_1^aA_2^bA_3^cA_4^d=1$, while $P^{(0)}_{abcd}A_1^aA_2^bA_3^cA_4^d=0$. Together with Eq.~\eqref{eq:appendix_euler_comass_upper}, this proves
\begin{equation}
\|\widehat e\|_{\rm c}=1, \label{eq:appendix_normalized_euler_comass}
\end{equation}
or equivalently
\begin{equation}
\|e\|_{\rm c}=\frac3{4\pi^2}. \label{eq:appendix_euler_comass}
\end{equation}
For $m\geq4$, we have therefore established
\begin{equation}
\|\widehat e\|_{\rm c}=\|\widehat p\|_{\rm c}=\|K^+\|_{\rm c}=\|K^-\|_{\rm c}=1. \label{eq:appendix_four_unit_comasses}
\end{equation}

\subsection{Vertices of the bounding hexagon and optimality}
\label{subsec:app_pointwise}

The unit-comass conditions in Eq.~\eqref{eq:appendix_four_unit_comasses} imply Eqs.~\eqref{eq:pontryagin_pointwise_constraint}--\eqref{eq:kappa_minus_pointwise_constraint}, so that every unit tangent four-plane $\xi$ maps inside the hexagon with vertices $(\pm1,0)$ and $(\pm1/2,\pm1)$ in the plane $(x,y)$ of the corresponding evaluated characteristic densities. All six vertices are attained. The plane in Eq.~\eqref{eq:appendix_euler_test_plane} gives $(x,y)=(1,0)$, and its reversed orientation gives $(-1,0)$. For $m\geq4$, we identify $\mathbb{R}^{4}$ with the quaternions and denote by $L_{0}=\mathbf{1}$, $L_{1}$, $L_{2}$ and $L_{3}=L_{1}L_{2}$ the real $4\times4$ matrices of left multiplication by $1$, $i$, $j$ and $k$. The four matrices $A_{a}=\frac{1}{2}L_{a}$, embedded in $\mathrm{Hom}(\mathbb{R}^{4},\mathbb{R}^{m})$, are orthonormal with respect to Eq.~\eqref{eq:appendix_real_projector_metric}, since $\mathrm{Tr}(L_{a}^{T}L_{b})=4\delta_{ab}$, and Eq.~\eqref{eq:appendix_real_curvature_matrix} gives curvatures in the span of $L_{1}$, $L_{2}$ and $L_{3}$, with $F(A_{0},A_{a})=\frac{1}{2}L_{a}$ and $F(A_{1},A_{2})=-\frac{1}{2}L_{3}$, together with its cyclic permutations. Using Eq.~\eqref{eq:appendix_so4_trace_identity}, a direct evaluation gives $P^{(0)}_{abcd}A_0^aA_1^bA_2^cA_3^d=-3$ and $E^{(0)}_{abcd}A_0^aA_1^bA_2^cA_3^d=-3/2$, namely $(x,y)=(-1/2,-1)$, and the reversed orientation gives $(1/2,1)$. The same construction with right multiplication by the unit quaternions exchanges the roles of the two $\mathfrak{su}(2)$ factors and gives $(x,y)=\pm(1/2,-1)$, depending on the orientation. 

Since the image is contained in the hexagon and contains its vertices, the hexagon is the convex hull of the image for $m\geq4$. As a consequence, the comass of any linear combination $\lambda\widehat e_{abcd}+\mu\widehat p_{abcd}$ is given by the support function of the hexagon, $\|\lambda\widehat e+\mu\widehat p\|_{\rm c}=\max\{|\lambda|,|\lambda|/2+|\mu|\}$, where the maximum is taken over the values at the vertices. The right-hand side of Eq.~\eqref{eq:joint_euler_pontryagin_bound} is, up to the factor $4\pi^{2}/3$, the gauge function of the hexagon evaluated at $(\chi_{2},P_{1})$. For any $(\lambda,\mu)$, the inequality $V_g^{(4)}\geq(4\pi^2/3)|\lambda\chi_2+\mu P_1|/\|\lambda\widehat e+\mu\widehat p\|_{\rm c}$ is therefore weaker than or equal to Eq.~\eqref{eq:joint_euler_pontryagin_bound}, and equality is reached by the normals to the faces of the hexagon, represented by $\widehat p_{abcd}$, $K^+_{abcd}$ and $K^-_{abcd}$. For $m\geq4$, the joint bound is therefore the optimal bound obtainable from the Euler and Pontryagin tensors.

\section{Periodic real-band projectors saturating the joint bound}
\label{app:explicit_periodic_real}

We verify the projector metrics, characteristic numbers and smooth gluing used in Sec.~\ref{subsec:explicit_real_models}. For the oriented hyperplane projector $P_{\mathrm E}=\mathbf 1_5-nn^T$ on $S^4$, where $n^Tdn=0$, direct differentiation gives
\begin{equation}
\frac12\operatorname{Tr}(\partial_iP_{\mathrm E}\partial_jP_{\mathrm E})=\partial_in\cdot\partial_jn. \label{eq:appendix_explicit_euler_metric}
\end{equation}
Its occupied real four-plane is $T_nS^4$, and therefore its Euler number is the Euler characteristic $\chi(S^4)=2$. The first Pontryagin class vanishes because $TS^4\oplus\mathbf 1\simeq\mathbf 1^5$. The volume of the induced unit four-sphere is $\mathrm{Vol}(S^4)=8\pi^2/3$, reproducing Eq.~\eqref{eq:explicit_euler_sphere_data}. Equivalently, on an oriented quantum-orthonormal tangent frame, the universal characteristic tensors evaluate to $(E^{(0)}_{abcd}u_1^au_2^bu_3^cu_4^d,\,P^{(0)}_{abcd}u_1^au_2^bu_3^cu_4^d)=(3,0)$ as in Eq.~\eqref{eq:appendix_euler_test_value}.

For the quaternionic-line projector, write $L(q)=q_0\mathbf 1_4+\sum_{a=1}^{3}q_aL_a$, where $L_a$ are the matrices of left multiplication by the quaternionic units. They satisfy $L(q)^TL(q)=|q|^2\mathbf 1_4$. Differentiating Eq.~\eqref{eq:explicit_hopf_projector} gives
\begin{equation}
\frac12\operatorname{Tr}(\partial_iP_{\mathrm H}\partial_jP_{\mathrm H})=\frac{4\sum_{a=0}^3\partial_iq_a\partial_jq_a}{(1+|q|^2)^2}. \label{eq:appendix_explicit_hopf_metric}
\end{equation}
The induced metric is the unit-round $S^4$ metric in stereographic coordinates, with volume density $16(1+|q|^2)^{-4}\,d^4q$, so that
\begin{equation}
\mathrm{Vol}_{g}(\mathbb{HP}^1)=16\int_{\mathbb R^4}\frac{d^4q}{(1+|q|^2)^4}=\frac{8\pi^2}{3}.
\label{eq:appendix_explicit_hopf_volume}
\end{equation}
At $q=0$, an oriented orthonormal tangent frame for the projector metric is given by the four matrices $A_a=L_a/2$, with $L_0=\mathbf 1_4$. The real Grassmannian calculations in Appendix~\ref{app:euler_pontryagin} give $(E^{(0)}_{abcd}u_1^au_2^bu_3^cu_4^d,\,P^{(0)}_{abcd}u_1^au_2^bu_3^cu_4^d)=(-3/2,-3)$ on this frame. Since the $Sp(2)$ action is transitive on $\mathbb{HP}^{1}$ and preserves both the metric and the characteristic tensors, their ratios to the volume density are constant on this four-sphere. Consequently,
\begin{equation}
\chi_2=-1,\qquad P_1=-2. \label{eq:appendix_explicit_hopf_charges}
\end{equation}
These are the two characteristic numbers in Eq.~\eqref{eq:explicit_hopf_data} for the stated orientation. Every connected regular submanifold calibrated by the first Pontryagin form is contained in one of these four-spheres \cite{GrossmanGu2001}.

A smooth map of degree $+1$ from a closed four-ball to $S^4$ that is constant on a boundary collar can be constructed in polar coordinates by sending $(r,\omega)$ to $(\sin f(r)\,\omega,\cos f(r))$, with a smooth monotone function $f$ running between the poles, chosen to be linear near the center and constant near the boundary. Its Jacobian has a fixed sign wherever it is nonzero, and precomposing with a reflection changes both the degree and the Jacobian sign. We take such maps of degree $+1$ and $-1$ on two disjoint four-balls in $T^4$. By composing with orientation-preserving target isometries, their boundary values under $P_{\mathrm E}$ and $P_{\mathrm H}$ can both be set equal to the same oriented projector $P_0$. The piecewise definition by the two compositions and by $P_0$ on the complement is therefore globally smooth. The integrals of the characteristic tensors add, while the quantum-volume densities have disjoint supports and integrate to the full target volumes because the Jacobians have fixed signs. This proves Eq.~\eqref{eq:explicit_periodic_global_data} and the exact global saturation Eq.~\eqref{eq:explicit_periodic_saturation}.

Reversing the lift of a sphere projector to the oriented Grassmannian changes the occupied Euler number and preserves the Pontryagin number, while a constant rotation in $SO(8)$ takes its oriented boundary value to the same base plane as the other spheres, which justifies the independent choices of sphere orientations in Sec.~\ref{subsec:spin_pair_saturation}.

For each glued projector, $H=\mathbf 1_8-2P$ has four eigenvalues at each of $-1$ and $+1$. Symmetric Fourier truncations $H_N$ converge to $H$ in $C^1$ and are real symmetric at each momentum. Once $\sup_{\mathbf k}\|H_N-H\|_{\mathrm{op}}<1$, the linear interpolation stays gapped about zero and preserves the topology of the occupied real bundle. The Riesz projector formula gives $C^1$ convergence of the occupied projectors. Their quantum volumes converge by continuity of $\sqrt{\det g}$ on positive semidefinite matrices, including on the constant regions. Thus finite-range Hamiltonians in each constructed charge sector approach the exact smooth minimum.

\section{Real-bundle rank and spin-lift qualifications}
\label{app:real_bundle_scope}

The self-dual and anti-self-dual splitting of $\mathfrak{so}(4)$ is defined for any oriented four-plane bundle $E$. A lift to $\mathrm{Spin}(4)$ exists when $w_2(E)=0$ and gives complex rank-two half-spin bundles $S^+$ and $S^-$. To fix all signs, we use formal Euler roots $x,y$, so that $p_1(E)=x^2+y^2$ and $e(E)=xy$ in the splitting principle \cite{MilnorStasheff1974}, and we choose the label $S^+$ for the weights $\pm(x+y)/2$ and $S^-$ for $\pm(x-y)/2$. The Chern classes then satisfy
\begin{equation}
 c_2(S^\pm)=-\frac{p_1(E)\pm2e(E)}{4}.
 \label{eq:half_spin_chern_classes}
\end{equation}
The coordinates $\nu_\pm$ in Eq.~\eqref{eq:spin_charge_coordinates} are therefore $-\langle c_2(S^\pm),[X^4]\rangle$ in the spin case, giving
\begin{equation}
 P_1=2(\nu_++\nu_-),\qquad \chi_2=\nu_+-\nu_-.
 \label{eq:spin_four_characteristic_relations}
\end{equation}
Their integrality is used only for the saturation construction, while the comass argument requires only the orientation of $E$.

The equality of the real-Grassmannian comasses and the pointwise optimality of their combinations have been proved for complementary rank $m\geq4$. For $1\leq m<4$, the corresponding inequalities follow by restricting the characteristic tensors from a higher-rank real Grassmannian. The physical eight-band saturation construction uses $m=4$, while for $m\geq5$ the complementary bundle does not carry an additional rank-four Euler class.

\IfFileExists{references.bib}{\bibliography{references}}{
  \IfFileExists{references(2).bib}{\bibliography{references(2)}}{\bibliography{references(1)}}}

\end{document}